\documentclass[11pt]{article}
\usepackage[T1]{fontenc}
\usepackage[utf8]{inputenc}
\usepackage{mathptmx}                 
\usepackage[margin=1in]{geometry}
\usepackage{amsmath,amssymb}
\usepackage{graphicx}
\usepackage{booktabs,longtable,array,calc}
\usepackage{caption}
\usepackage{xcolor}
\usepackage[authoryear,round,semicolon]{natbib}   
\usepackage{listings}                 
\usepackage{url}
\usepackage[hidelinks]{hyperref}
\usepackage{lineno}                   
\AtBeginDocument{}

\title{The Planetary Nebulae Morphology Literature:\\
Temporal Co-citation Geometry and Higher-Order Structure}
\author{Edwin A. Henneken\thanks{Center for Astrophysics $\vert$ Harvard \& Smithsonian,
60 Garden Street, Cambridge, MA 02138, USA. E-mail: \href{mailto:ehenneken@cfa.harvard.edu}{ehenneken@cfa.harvard.edu}.
ORCID: \href{https://orcid.org/0000-0003-4264-2450}{0000-0003-4264-2450}.}}
\date{}

\begin{document}
\maketitle

\begin{abstract}
\citet{small1974} used triple overlaps in a circle model of co-citation for a single snapshot. We extend the model to annual epochs (1996--2025), using NASA Astrophysics Data System citations to eight planetary nebulae morphology papers, and test it at triple and quadruple order. Triple-overlap areas computed from single and pairwise counts reconstruct all 56 observed tri-citation counts (Pearson $r = 0.955$; RMSE 4.2 citations), outperforming local lower-order baselines and approaching a global eight-seed maximum-entropy model that uses all 28 pairwise counts (RMSE 3.5). Raw pairwise cohesion on a fixed core of 14 pairs decays as a power law (exponent 0.31--0.40, depending on the time origin), but mean radius growth accounts for about 92\% of the endpoint logarithmic decline (a descriptive decomposition), and size-normalized cohesion changes by only $-5$\% (95\% CI $-10$ to $-1$\%), while cosine and Jaccard similarities fall by 15--16\%. Size normalization also changes the interpretation of an individual paper: the raw centrality lead of \citet{soker1994} is largely a size effect. Quadruple results depend on placement order and are exploratory. Raw geometric distance therefore conflates scale growth with changes in relative co-citation structure.

\end{abstract}

\noindent\textbf{Keywords:} co-citation analysis; bibliometric mapping; temporal citation dynamics;
tri-citation analysis; cluster cohesion; scale growth

\section{Introduction}\label{sec:1}

The study of how scientific documents relate to one another through citation networks has a long history in information science, dating to the foundational work of \citet{garfield1955} on citation indexing and \citet{price1965} on networks of scientific papers. Co-citation analysis---the measurement of how frequently two documents are cited together in later literature---was introduced independently by \citet{small1973} and \citet{marshakova1973} as a way to quantify intellectual proximity between papers. Unlike direct citation, which is a directed relationship from citing to cited paper, co-citation is a symmetric measure derived from the judgment of the broader citing community: two papers that are frequently cited together are perceived by that community as intellectually related.

\citet{small1974} extended this foundation by developing a geometric representation of co-citation clusters. In his framework, each cited document is represented as a circle in two-dimensional subject space, with area proportional to its citation frequency. The model implicitly assumes a uniform distribution of the citing community over each circle; documents with heterogeneous citing sub-communities will have their sub-theme structure averaged out in the pairwise distances, a limitation we acknowledge alongside Small. The overlap area between two circles corresponds to their co-citation frequency, allowing the distance between circle centers to be solved numerically. Multidimensional scaling (MDS) then places the documents in a two-dimensional map whose geometry reflects the intellectual structure of the specialty. Small demonstrated this approach on a cluster of six particle physics papers concerned with strong interaction scaling, showing that founding papers occupied the periphery of the map while consolidating papers sat near the center. Small also introduced the extension to tri-citation---the simultaneous citation of three documents---showing that the triple-overlap area of three circles predicts three-way co-citation counts with comparable accuracy to the pairwise model.

This geometric model captures the structure of a specialty at a single point in time. Scientific specialties, however, are dynamic: papers are published, accumulate citations, form new co-citation relationships, and are eventually superseded or absorbed into the background literature. Extending Small's static model with a temporal dimension offers the prospect of tracking how the intellectual structure of a specialty evolves---which papers rise to centrality, which decline, and how the arrangement of a cluster changes as it grows. The well-established Matthew Effect of preferential attachment in citation networks \citep{merton1968,price1976,barabasi1999}---whereby highly cited papers attract further citations at a disproportionate rate---suggests that the dynamics of co-citation clusters may be partly tractable from the growth of citation counts alone.

Planetary nebulae (PNe) provide an attractive domain for this analysis. The PN morphology literature is a well-defined specialty with clear founding papers, a compact set of highly co-cited reference works, and a citation history extending across several decades in the ADS. The field has passed through recognizable phases: early observational classification \citep{balick1987}, the emergence of shaping mechanism models \citep{kwok1978,soker1994,sahai1998}, the maturation of the binary hypothesis \citep{bond1990,demarco2009}, and the synthesis provided by the \citet{balick2002} Annual Reviews article. These phases should be recoverable from the co-citation record.

Temporal extensions of co-citation mapping have a long history: longitudinal cluster studies \citep{small1977}, growth-area detection \citep{small2006}, and time-sliced maps in software such as CiteSpace \citep{chen2006} and VOSviewer \citep{vaneck2010}, which build on the clustering and mapping tradition of \citet{smallgriffith1974}, \citet{small1999} and \citet{braam1991}, whose second part \citep{braam1991b} concerns dynamical aspects. These approaches map clusters at each time slice or follow their evolution; to our knowledge they do not track the circle-model geometry of a fixed set of documents through time with a normalization that separates scale growth from relative arrangement, and they do not model the overlap of three or more documents; the latter connects to the study of higher-order interactions in networks \citep{battiston2020}. Two aspects of Small's model make a temporal extension subtle. First, circle areas are proportional to cumulative counts, so, under a common rescaling of the counts (equivalently, at unchanged normalized separations), every distance in the map grows as the specialty accumulates citations; a decline in an inverse-distance measure therefore mixes scale growth with change in the relative arrangement of the documents. Second, quantities derived from four circles depend on a geometric placement that pairwise distances do not fully determine (for three circles the local geometry is determined once the triangle inequality holds and the distances are unique). We treat both issues explicitly.

The ADS provides an unusually complete citation network for the astronomical literature, with approximately 365 million citation edges in the bulk export used here. The bulk citation export used in this analysis was retrieved in June 2026 and constitutes the fixed data snapshot for all results reported here. Coverage is good from 1996 onward; earlier years have sparser electronic records and were excluded from the analysis window.

This paper is organized as follows. Section~\ref{sec:2} describes the co-citation geometry following \citet{small1974}, including the circle model, its extension to tri-citation, and our temporal extension with three scalar metrics. Section~\ref{sec:3} describes the ADS data sources and preprocessing. Section~\ref{sec:4} presents the results. Section~\ref{sec:5} discusses the scientific interpretation. Section~\ref{sec:5.6} gives the scale-growth interpretation, with a growth-based scaling argument in the Supplementary Material (Section~S1), and Section~\ref{sec:conc} concludes. Appendix A provides step-by-step pseudo-code for the full analysis pipeline.

\section{Method}\label{sec:2}

\subsection{Overview}\label{sec:2.1}

\begin{figure}[htbp]
\centering
\includegraphics[width=\linewidth]{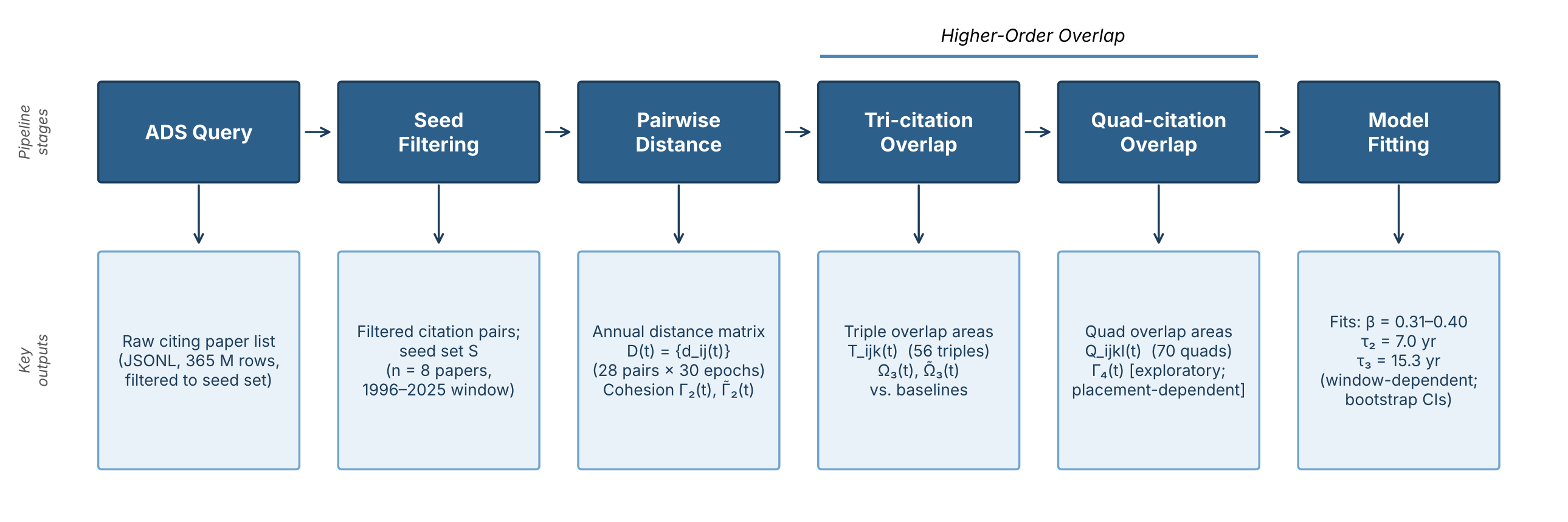}
\caption{Overview of the analysis pipeline. Top row: the six processing stages (the two higher-order stages are grouped). Bottom row: the key output of each stage, using the notation of Table~\ref{tab:notation} (Section~\ref{sec:2.2}). The two Higher-Order Overlap stages share the same geometric engine (grid integration of n-circle intersection areas) applied independently to all $\binom{8}{3}$ = 56 triples and $\binom{8}{4}$ = 70 quadruples. Model Fitting reports the fitted exponent $\beta$ and timescales with 95 \% bootstrap intervals; $\tau_{3}$ by an approximate residual-resampling bootstrap because of the cost of triple-area integration (Section~\ref{sec:2.9}). See Appendix A for full pseudo-code.}\label{fig:1}
\end{figure}

Figure~\ref{fig:1} shows the analysis pipeline. Raw ADS citation data are queried and filtered to the seed set, pairwise distances are computed at each annual epoch, higher-order (tri- and quad-citation) overlap areas are derived from those distances, and scalar metrics are fitted by power-law and exponential models (exponent $\beta$ and timescales $\tau_{2}$, $\tau_{3}$); scale-free versions of the metrics separate geometric scale growth from changes in relative geometry. Pseudo-code for each stage is provided in Appendix A.

\subsection{Notation}\label{sec:2.2}

Table~\ref{tab:notation} collects all symbols used in this paper. Uppercase C denotes cumulative counts; lowercase $c^{min}$ denotes threshold parameters. Subscript indices $i, j, k, l$ always refer to seed papers in $S$. All counts are binary per citing paper. The analysis window is [$Y_{0}$, $Y_{1}$] = [1996, 2025].

\begingroup\small
\begin{longtable}[]{@{}
  >{\raggedright\arraybackslash}p{(\columnwidth - 4\tabcolsep) * \real{0.1667}}
  >{\raggedright\arraybackslash}p{(\columnwidth - 4\tabcolsep) * \real{0.4231}}
  >{\raggedright\arraybackslash}p{(\columnwidth - 4\tabcolsep) * \real{0.4103}}@{}}
\caption{Notation, parameters, and derived quantities used throughout this paper.}\label{tab:notation} \\
\toprule\noalign{}
\textbf{Symbol} & \textbf{Definition} & \textbf{Notes / units}  \\
\midrule\noalign{}
\endfirsthead
\toprule\noalign{}
\textbf{Symbol} & \textbf{Definition} & \textbf{Notes / units}  \\
\midrule\noalign{}
\endhead
\bottomrule\noalign{}
\endlastfoot
\multicolumn{3}{@{}l@{}}{%
\emph{\textbf{Indices and sets}}}  \\
$i, j, k, l$ & Seed paper indices & $\in$ S  \\
S & Seed set of $n = 8$ papers & S = \{1, \ldots, 8\}  \\
$\mathcal{K}$ & Core set of pairs valid at the start year $s$ (14 pairs, six seeds) & Half-coverage rule  \\
t & Epoch year (integer) & t $\in$ \{1996, \ldots, 2025\}  \\
p & Citing paper (ADS record) & p $\in$ ADS citation network (refereed or not)  \\
& Cumulative counts (uppercase C) &  \\
$C_{i}(t)$ & Cumulative citation count for seed paper $i$ & Each p counts at most once  \\
$C_{ij}(t)$ & Cumulative co-citation count for pair $(i, j)$ & Symmetric: $C_{ij} = C_{ji}$  \\
$C_{ijk}(t)$ & Cumulative tri-citation count for triple $(i, j, k)$ & Citing all three of $i, j, k$  \\
$C_{ijkl}(t)$ & Cumulative quad-citation count for quadruple ($i$,$j$,$k$,$l$) & Citing all four; same single-pass as $C_{ijk}$  \\
$\Delta C_{i}(t)$ & Annual citation increment & $C_{i}(t) - C_{i}(t-1)$  \\
$\Delta C_{ij}(t)$ & Annual co-citation increment & $C_{ij}(t) - C_{ij}(t-1)$  \\
& Circle model geometry &  \\
$r_{i}(t)$ & Circle radius for paper $i$ at epoch $t$ & $r_{i} = \sqrt{C_{i}/\pi }$  \\
$A(r_{i}$, $r_{j}$, $d_{ij}$) & Lens area of two circles & A = $C_{ij}$ defines $d_{ij}$  \\
$d_{ij}(t)$ & Pairwise intellectual distance & Solved from lens area equation  \\
$T_{ijk}(t)$ & Predicted triple-overlap area & Grid integration over triple intersection  \\
$Q_{ijkl}(t)$ & Predicted quad-overlap area & Grid integration; corrected trilateration  \\
& Parameters and thresholds &  \\
$Y_{0}$, $Y_{1}$ & Analysis window endpoints & $Y_{0} = 1996$, $Y_{1} = 2025$  \\
$c^{min}$ & Minimum co-citation threshold & Baseline $c^{min} = 5$  \\
$T^{min}$ & Minimum predicted triple area & Baseline $T^{min} = 0.1$  \\
$n^{grid}$ & Grid resolution for integration & $n^{grid} \in [350$, 2500]  \\
& Scalar metrics &  \\
$\kappa_{i}(t)$ & Geometric centrality of paper $i$ & $\kappa_{i} = 1 / \langle  d_{ij}(t)\rangle$  \\
$G_{i}(t)$ & Co-citation growth rate of paper $i$ & $\Sigma_{j\neq i} \Delta C_{ij}(t)$  \\
$\Gamma_{2}(t)$ & Pairwise cluster cohesion & 1 / $\langle  d_{ij}(t)\rangle$; units: 1/length  \\
$\Omega_{3}(t)$ & Mean triple-overlap attenuation & 1 / $\langle  T_{ijk}(t)\rangle$; units: 1/area  \\
$\Gamma_{4}(t)$ & Quadruple cluster cohesion (exploratory) & 1 / $\langle  Q_{ijkl}(t)\rangle$  \\
& Exponential fit parameters &  \\
$\tau_{2}$, $\tau_{3}$ & Cohesion / attenuation fit timescales & Window-dependent fit descriptors: $\Gamma(t)$ or $\Omega(t) = a\cdot \exp(-(t-t_{0})/\tau ) + c_{\infty }$  \\
$c_{\infty }$ & Fitted asymptotic floor & Parameter of the exponential form; window dependent, not a physical quantity  \\
$\beta$ & Power-law cohesion exponent & Fit of $\Gamma_{2}(t) \propto (t-t_{0})^{-\beta }$; descriptive  \\
$\tilde\Gamma_{2}(t)$, $\tilde\Omega_{3}(t)$ & Scale-free cohesion and triple overlap & $1/\langle d_{ij}/(r_{i}+r_{j})\rangle$; $1/\langle T_{ijk}/\pi r_{\min}^{2}\rangle$; dimensionless  \\
$\tilde\Gamma_{4}(t)$ & Scale-free quadruple overlap (exploratory) & $1/\langle Q_{ijkl}/\pi r_{\min}^{2}\rangle$; dimensionless  \\
$\tilde\kappa_{i}(t)$ & Size-normalized centrality of paper $i$ & $1/\langle d_{ij}/(r_{i}+r_{j})\rangle_{j}$ over at least three valid partners; dimensionless  \\
\end{longtable}
\endgroup

\emph{Note: pair distance $d_{ij}(t)$ is undefined when $C_{ij}(t) < c^{min} = 5$, or when the lens-area equation has no solution. All metrics involving $d_{ij}$ are computed only over valid pairs at each epoch.}

\subsection{Co-citation frequency and the circle model}\label{sec:2.3}

Following \citet{small1973}, the cumulative co-citation count $C_{ij}(t)$ for two seed papers $i$ and $j$ is the number of citing papers published in [$Y_{0}$, t] that cite both $i$ and $j$. It is symmetric: $C_{ij}(t) = C_{ji}(t)$. The cumulative citation count $C_{i}(t)$ is the number of citing papers that cite seed paper $i$ in [$Y_{0}$, t].

\citet{small1974} proposed representing each cited document as a circle in two-dimensional subject space, with area proportional to citation count: $Area_{i}(t) = C_{i}(t) = \pi r_{i}(t)^{2}$, giving $r_{i}(t) = \surd(C_{i}(t)/\pi )$. Under the uniform-density assumption, the co-citation count of two overlapping circles equals the lens area $A(r_{i}$, $r_{j}$, $d_{ij}$) = $C_{ij}(t)$. Given $C_{i}$, $C_{j}$, and $C_{ij}$, the pairwise distance $d_{ij}(t)$ is solved numerically using Brent's bracketing method (tolerance $10^{-6}$) in the range (| $r_{i}-r_{j}|$, $r_{i}+r_{j}$). The resulting matrix $D(t)$ = \{$d_{ij}(t)$\} encodes pairwise intellectual distances as perceived by the citing community.

We validate our implementation against \citeauthor{small1974}'s~\citeyearpar{small1974} Tables 2 and 3, finding agreement to within rounding precision for all geometrically consistent pairs.

\subsection{Hill model}\label{sec:2.4}

\citet{small1974} also proposed a ``hill model'' in which each cited document is represented by a two-dimensional Gaussian probability density function. The hill model gives a slightly improved MDS stress compared to the circle model when all document standard deviations are assumed equal \citep{small1974}. We implement both models but use the circle model for the temporal analysis reported here, as it is the original formulation and does not require an additional free parameter $\sigma$.

\subsection{Temporal extension}\label{sec:2.5}

We extend Small's static model to a dynamic analysis by computing $D(t)$ at each annual epoch $t$ $\in$ \{1996,\ldots,2025\}. Cumulative rather than annual counts are used because the circle-model radii must reflect the total citing community up to the epoch, not only the most recent year's activity.

A pair $(i, j)$ is geometrically valid at epoch $t$ if $C_{ij}(t) \geq c^{min} = 5$ and the lens-area equation has a solution in the valid range; otherwise $d_{ij}(t)$ is missing. Sensitivity to $c^{min} \in \{3$, 5, 10\} is reported in Section~\ref{sec:2.9}.

\subsection{Higher-order overlap computation}\label{sec:2.6}

Triple overlap areas $T_{ijk}(t)$ are computed from the local triangle geometry defined by the three pairwise distances \{$d_{ij}(t)$, $d_{ik}(t)$, $d_{jk}(t)$\} and radii \{$r_{i}(t)$, $r_{j}(t)$, $r_{k}(t)$\}. Circle $i$ is placed at the origin, circle $j$ on the positive x-axis at distance $d_{ij}$, and circle $k$ is triangulated from $d_{ik}$ and $d_{jk}$. This placement is used only when the triangle inequality holds for all three distances (within tolerance $10^{-6}$); otherwise the triple is excluded. The triple overlap area is computed by grid integration over an $n^{grid} \times n^{grid}$ grid, with $n^{grid} \in [350$, 2500] depending on figure quality requirements. This approach is independent of the MDS embedding. Full pseudo-code is given in Appendix A, Algorithm C.

For quadruple overlaps $Q_{ijkl}(t)$, circles 1--3 are placed by exact triangulation (a quad is rejected if the three distances of the first three circles violate the triangle inequality). The fourth circle is placed by least-squares minimization of the squared distance residuals to the three placed circles, since the six pairwise distances of four circles in general cannot be simultaneously satisfied in the plane. The optimizer (Nelder--Mead) is started from both sides of the line through the first two centers, and the solution with the smaller residual is kept. For every run we record the optimizer's success flag and whether the objective is finite; in the PN data all 10,568 runs used for the quad placements (all epochs, 1996--2025) converged with finite objectives, so no placement is excluded or altered by a failed optimization. The normalized placement residual is the square root of the summed squared residuals of the three distances (a norm, not an RMS; divide by $\sqrt{3}$ for the RMS), divided by the mean distance to the three reference circles. Because the placement depends on which circle is placed last, we report results for each of the four choices and for the quad area averaged over them (Section~\ref{sec:4.5}). All quad quantities use one convention: seeds in sorted order, the eligible set of quads with six valid pairs for which all four placements succeed, grid integration with $n^{\mathrm{grid}} = 500$ for every placement, and zero areas retained in the means; the numbers of quads with positive overlap are reported separately. We also report the share of the squared eigenvalues of the double-centred Gram matrix of the four-point distance matrix that is carried by the third and fourth eigenvalues (zero for an exactly planar configuration), and call a Gram matrix non-negative if its smallest eigenvalue exceeds $-10^{-9}$ times the largest. If one circle lies entirely inside another, the lens-area equation has no interior solution and the distance is set to $|r_{i}-r_{j}|$ (full containment). Full containment does not determine the distance, since any separation up to $|r_{i}-r_{j}|$ is consistent with it; $|r_{i}-r_{j}|$ is a convention. It does not occur in the PN data (0 of 660 pair-epochs with $C_{ij}\geq c^{min}$). The numerical tolerances are $10^{-9}$ for detecting the boundary case and $10^{-6}$ for the root finder (Appendix~\ref{sec:B} also derives the distance equation, the scale-invariance argument and the closed-form overlap areas).

We verified numerically that at $n^{\mathrm{grid}} = 500$ the relative error versus the $n^{\mathrm{grid}} = 5000$ reference is below 0.5 \% for all representative triples tested; convergence data are available in the code repository. Quadruple cohesion $\Gamma_{4}(t)$ is treated as exploratory given the sparser four-way citation signal (121 unique citing papers triggering at least one quad event, versus 293 for triples; see Section~\ref{sec:4.5} and Figure~\ref{fig:12}).

\subsection{Scalar metrics}\label{sec:2.7}

From the distance matrix $D(t)$ at each epoch we derive three scalar metrics. Geometric centrality: $\kappa_{i}(t) = 1 / \langle  d_{ij}(t)\rangle$, defined for a paper with at least three valid partner distances. Co-citation growth rate: $G_{i}(t) = \Sigma_{j\neq i} \Delta C_{ij}(t)$. Pairwise cluster cohesion: $\Gamma_{2}(t) = 1 / \langle  d_{ij}(t)\rangle$, the inverse mean distance over a set of valid pairs (units: 1/length). The pair set used for the temporal fits is a fixed core set, defined in Section~\ref{sec:2.8}; the series over all pairs valid at each epoch is shown for reference.

\emph{Scale growth.} In the circle model, areas are proportional to counts. If all counts were multiplied by a common factor $\lambda$, radii and all distances would be multiplied by $\sqrt{\lambda}$, so $\Gamma_{2}$ would fall as $\lambda^{-1/2}$, and the triple and quad overlap areas would be multiplied by $\lambda$, so $\Omega_{3}$ and $\Gamma_{4}$ would fall as $\lambda^{-1}$, with no change in the relative arrangement. Raw $\Gamma_{2}$, $\Omega_{3}$ and $\Gamma_{4}$ therefore mix scale growth with relative geometry. ``Scale-free'' here means invariant to a common multiplicative rescaling of all counts (with the same pairs valid and the same containment convention); it does not mean independent of every change in citation volume or in the imbalance between citation counts, since $d_{ij}/(r_{i}+r_{j})$ depends on both the relative overlap and the radius ratio. We define scale-free versions: $\tilde\Gamma_{2}(t) = 1/\langle d_{ij}/(r_{i}+r_{j})\rangle$ over the core pairs, and $\tilde\Omega_{3}(t) = 1/\langle T_{ijk}/(\pi r_{\min}^{2})\rangle$ over a fixed set of triples, where $r_{\min}$ is the smallest of the three radii; both are dimensionless and unchanged under a common rescaling of counts (verified by a unit test in the code). To quantify the share of the decline of $\Gamma_{2}$ that is due to radius growth, let $R_{p} = r_{i}+r_{j}$ and $u_{p} = d_{ij}/R_{p}$ for a core pair $p$, $\bar R = \langle R_{p}\rangle$, and $u^{w} = \langle R_{p}u_{p}\rangle/\bar R$ the radius-weighted normalized separation. Then $\Gamma_{2} = 1/(\bar R u^{w})$ exactly and, between the start year $s$ and a later epoch $t$, $\ln[\Gamma_{2}(s)/\Gamma_{2}(t)] = \ln[\bar R(t)/\bar R(s)] + \ln[u^{w}(t)/u^{w}(s)]$. We call the first term divided by the left-hand side the \emph{share of the endpoint logarithmic decline associated with mean radius growth}. It is a descriptive decomposition, not a causal fraction and not a share of the linear decline, and it uses $u^{w}$, not the unweighted $\tilde\Gamma_{2}$ ($1/\langle u_{p}\rangle$ differs from $1/u^{w}$ by the covariance of $R_{p}$ and $u_{p}$). As a reference, the \emph{scale-only prediction} of raw $\Gamma_{2}$ holds each pair's normalized separation $u_{ij} = d_{ij}/(r_{i}+r_{j})$ at its start-year value and lets only the radii grow; the same endpoint share can be computed for this reference, $\ln[\Gamma_{2}(s)/\Gamma_{2,\mathrm{ref}}(t)]/\ln[\Gamma_{2}(s)/\Gamma_{2}(t)]$, and the maximum relative difference $|\Gamma_{2,\mathrm{ref}}/\Gamma_{2}-1|$ over the epochs of the window (the denominator is the observed raw $\Gamma_{2}$) measures how closely the reference reproduces the raw series.

For triple-order structure we define the mean triple-overlap attenuation $\Omega_{3}(t) = 1 / \langle  T_{ijk}(t)\rangle$, where the mean is taken over all triples with predicted area above the threshold $T^{\mathrm{min}} = 0.1$ (units: 1/area). We use the label $\Omega_{3}$ rather than $\Gamma_{3}$ to make explicit that this metric is dimensionally distinct from the pairwise cohesion $\Gamma_{2}$: $\Omega_{3}$ has units of 1/area while $\Gamma_{2}$ has units of 1/length. The timescale $\tau_{3}$ is the exponential-fit timescale of $\Omega_{3}(t)$; like $\tau_{2}$ it depends on the fitting window and support, and $\tau_{2}$ and $\tau_{3}$ are not comparable as rates. Quadruple cohesion $\Gamma_{4}(t) = 1 / \langle  Q_{ijkl}(t)\rangle$ is defined analogously and treated as exploratory.

\subsection{Temporal model fitting}\label{sec:2.8}

The number of valid pairs grows over the observation window (from 3 in 1996 to all 28 only in 2011), so the mean over all valid pairs changes composition from epoch to epoch and mixes a change in membership with a change in distance. To remove this confound we use a fixed core set. The start year $s$ is the first epoch at which at least half of the maximum number of pairs ($\lfloor 28/2\rfloor = 14$) are valid, which gives $s = 2000$; the core set $\mathcal{K}$ is the set of pairs valid at $s$. Because cumulative counts do not decrease, every pair in $\mathcal{K}$ remains valid at all later epochs, and $\Gamma_{2}(t)$ is computed from $\mathcal{K}$ alone for $t \geq s$. The core set contains six of the eight seed papers. As a second view we report $s = 2011$, the first epoch with all 28 pairs valid.

All fits use nonlinear least squares on the linear scale (scipy \texttt{curve\_fit}; the same loss for every model, so that fits differ only in functional form and origin). We fit $\Gamma_{2}(t)$ in two parametrizations. The three-parameter exponential decay is $\Gamma(t) = a\,\exp\!\left[-(t-s)/\tau\right] + c_{\infty}$, where $\tau$ is the fit timescale and $c_{\infty }$ is a fitted floor of the functional form, not evidence of residual long-run structure ($0.5 \le \tau \le 200$ yr). The power law is $\Gamma(t) = A\,(t-t_{0})^{-\beta}$, fitted with the time origin $t_{0}$ as a free parameter ($1900 \le t_{0} \le s - 0.5$). Because $\beta$ depends on the assumed origin, we also report $\beta$ at the fixed origin 1995, one year before the first epoch of the counts. Fits start from log--log estimates, with $\beta \in [0.05, 5]$ for the free-origin fit. We take $\beta$ as the primary descriptor of the decay, since $\tau$ depends on the fitting window (Section~\ref{sec:2.9}). The triple attenuation $\Omega_{3}(t)$ is fitted with the exponential form over all epochs at which triples are valid; because the set of valid triples grows with time, we also analyse $\Omega_{3}$ and $\tilde\Omega_{3}$ on a fixed set of triples, selected by the same half-coverage rule (valid at the first epoch with at least half of the maximum number of valid triples, and valid at all later epochs), which gives 30 triples from 2004.

\subsection{Robustness and uncertainty quantification}\label{sec:2.9}

We assess the robustness of the fitted quantities in four ways. First, we apply a year-stratified citing-document bootstrap. Within each calendar year, citing papers are resampled with replacement together with their complete vectors of cited seeds, so each paper's co-citations stay intact and the number of citing papers per year is preserved; annual and cumulative counts, distances and fits are then recomputed. The headline intervals (Section~\ref{sec:4.3}) use $n = 1000$ resamples with the start year and core set recomputed in each resample by the half-coverage rule; all 1000 resamples are usable, and the start year is 2000 in 685 of them (1999--2004 overall). As a conditional variant we keep the original core set and start year; in 298 of 1000 resamples a core pair falls below $c^{min}$, so that interval is conditional on the 702 usable resamples; it reflects fit variability given the original core and start year, and is affected by the rejection of resamples in which a core pair falls below $c^{min}$. A second conditional variant avoids that rejection: the entire observed history through the start year (1996--2000) is held fixed, together with the observed start year and 14-pair core, and only the later years (2001--2025) are resampled within calendar year. Because the cumulative counts through 2000 are observed, no core pair can fall below $c^{min}$ and all 1000 resamples are usable; this interval estimates variability conditional on the initial state. The estimand is the variability of the adaptive procedure (start year, core set and fits) conditional on the eight seeds, the observed annual volumes and within-year exchangeability of citing papers; the headline interval is therefore not exclusively uncertainty for the original 14 pairs, and it describes a hypothetical citing process, not measurement error in the deterministic ADS snapshot. Failed fits are recorded as missing; all 1000 fits are valid for every reported statistic. The seed set and the sampling window are not resampled: the intervals describe sampling variability of the citing records given the eight seeds, not the choice of seeds (see the leave-one-out analysis below). For $\tau_{3}$, a citing-document bootstrap exceeds available compute time; we use an approximate residual-resampling bootstrap of the exponential fit ($n = 2000$), conditional on the fitted curve and on exchangeable residuals; because the cumulative series is serially dependent, this interval is indicative and the range of the sensitivity grid (4--50 yr) is the more honest summary.

Second, we report a sensitivity grid: $\tau_{2}$ and $\tau_{3}$ are refitted for all combinations of $c^{min} \in \{3$, 5, 10\} and start year $Y_{0} \in \{1996$, 1998, 2000\}, giving a 3 $\times$ 3 grid of nine settings. $\tau_{2}$ varies moderately (range 4.0--8.9 yr, with $\beta$ between 0.38 and 0.46 at the origin one year before the first epoch, and between 0.26 and 0.36 with free origin) while $\tau_{3}$ is highly sensitive (range 4--50 yr), reflecting the geometric amplification of threshold effects at triple order.

Third, we vary the start year of the fixed-core fit (Table~\ref{tab:window}). The exponential timescale $\tau_{2}$ generally increases with start year, from 5.9 yr (start 1999) to 14.5 yr (start 2008), although it falls to 10.2 yr for the 2011 start (10--15 yr for starts 2005--2011), as expected when an approximate power law is fitted by an exponential over a later and shorter window; $\beta$ at the fixed origin stays between 0.38 and 0.43, and the scale-free exponent stays within $\pm 0.03$ of zero. We therefore treat $\tau_{2}$ as a window-dependent descriptor and $\beta$ as the headline.

\begin{figure}[htbp]
\centering
\includegraphics[width=\linewidth]{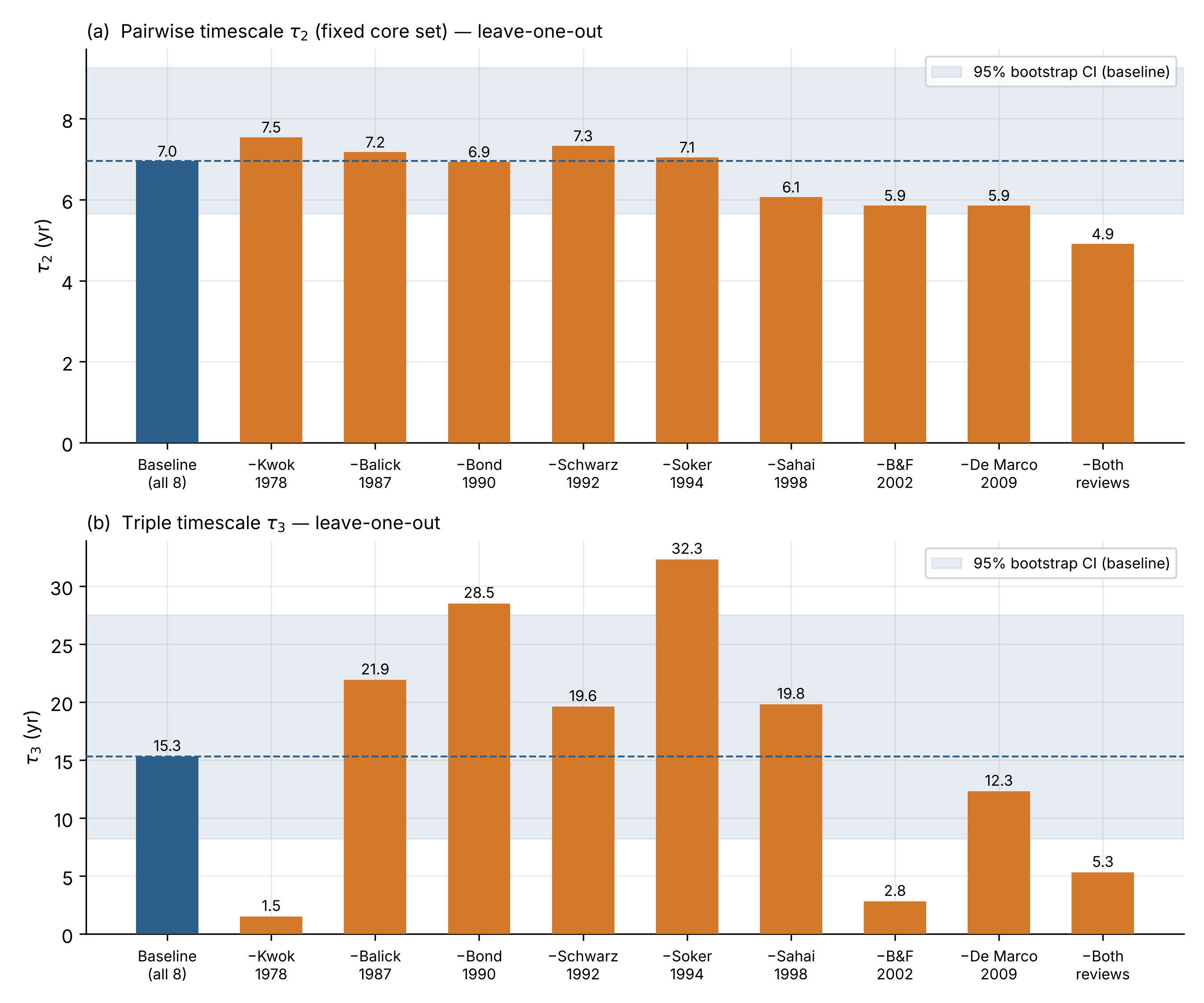}
\caption{Leave-one-out seed set sensitivity for $\tau_{2}$ (panel a) and $\tau_{3}$ (panel b). Each bar shows the point estimate obtained by removing one seed paper (orange) compared to the baseline all-eight result (blue). The shaded band shows the 95 \% bootstrap interval of Sections~\ref{sec:4.3} and \ref{sec:4.4.3}. $\tau_{2}$ is stable across all variants; $\tau_{3}$ varies widely, with the largest decreases after removal of \citet{kwok1978} or \citet{balick2002} and the largest increases after removal of \citet{soker1994} or \citet{bond1990}.}\label{fig:2}
\end{figure}

Fourth, as a seed set sensitivity check, we apply a leave-one-out procedure: each of the eight seed papers is removed in turn and $\tau_{2}$ (with the half-coverage start year and core set recomputed) and $\tau_{3}$ are refitted as point estimates. We additionally test targeted removal of both review articles \citep{balick2002,demarco2009}. Results are shown in Figure~\ref{fig:2} and Table~\ref{tab:loo}.

The pairwise timescale $\tau_{2}$ is stable across all variants: the nine leave-one-out and targeted-removal values span 4.9--7.5 yr, all but one within the 95 \% bootstrap confidence interval [5.5, 8.0] yr (the exception is the removal of both review articles, which gives 4.9 yr, with a shorter window because only eight pairs are then available). The power-law exponent is equally stable: $\beta$ at the fixed origin lies between 0.39 and 0.42 for all nine variants, and the scale-free exponent between 0.00 and 0.06. No individual seed paper drives the pairwise cohesion result. The triple timescale $\tau_{3}$ is substantially more variable (range 1.5--32 yr); the largest decreases follow removal of \citet{kwok1978} or \citet{balick2002}, and the largest increases follow removal of \citet{soker1994} or \citet{bond1990}, reflecting the geometric amplification of triple-overlap sensitivity to loss of highly connected seed papers.

\begingroup\small
\begin{longtable}[]{@{}
  >{\raggedright\arraybackslash}p{(\columnwidth - 8\tabcolsep) * \real{0.3269}}
  >{\raggedright\arraybackslash}p{(\columnwidth - 8\tabcolsep) * \real{0.1683}}
  >{\raggedright\arraybackslash}p{(\columnwidth - 8\tabcolsep) * \real{0.1683}}
  >{\raggedright\arraybackslash}p{(\columnwidth - 8\tabcolsep) * \real{0.1683}}
  >{\raggedright\arraybackslash}p{(\columnwidth - 8\tabcolsep) * \real{0.1683}}@{}}
\caption{Leave-one-out seed set sensitivity: fitted $\tau_{2}$ and $\tau_{3}$ (point estimates) for each removal variant.}\label{tab:loo} \\
\toprule\noalign{}
\textbf{Variant} & \textbf{$\tau_{2}$ (yr)} & \textbf{$\Delta \tau_{2}$ (yr)} & \textbf{$\tau_{3}$ (yr)} & \textbf{$\Delta \tau_{3}$ (yr)}  \\
\midrule\noalign{}
\endfirsthead
\toprule\noalign{}
\textbf{Variant} & \textbf{$\tau_{2}$ (yr)} & \textbf{$\Delta \tau_{2}$ (yr)} & \textbf{$\tau_{3}$ (yr)} & \textbf{$\Delta \tau_{3}$ (yr)}  \\
\midrule\noalign{}
\endhead
\bottomrule\noalign{}
\endlastfoot
Baseline (all 8 seeds) & 6.95 & --- & 15.3 & ---  \\
$-$\citet{kwok1978} & 7.55 & +0.59 & 1.5 & $-13.8$  \\
$-$\citet{balick1987} & 7.18 & +0.22 & 21.9 & +6.6  \\
$-$\citet{bond1990} & 6.94 & $-0.02$ & 28.5 & +13.2  \\
$-$\citet{schwarz1992} & 7.33 & +0.38 & 19.6 & +4.3  \\
$-$\citet{soker1994} & 7.05 & +0.10 & 32.3 & +17.0  \\
$-$\citet{sahai1998} & 6.07 & $-0.89$ & 19.8 & +4.5  \\
$-$\citet{balick2002} & 5.86 & $-1.09$ & 2.8 & $-12.5$  \\
$-$\citet{demarco2009} & 5.86 & $-1.09$ & 12.3 & $-3.0$  \\
$-Both$ reviews ($-B\&F$, $-DeM$) & 4.91 & $-2.04$ & 5.3 & $-10.0$  \\
\end{longtable}
\endgroup

\emph{Note: point estimates only; no bootstrap CIs computed for individual variants. $\tau_{2}$ is the fixed-core fit with the start year recomputed for each variant.}

\begin{table}[htbp]
\centering\small
\caption{Dependence of the fixed-core fit on the start year. $N_{p}$ is the number of core pairs (all valid from the start year onward); $\beta_{1995}$ is the power-law exponent at the fixed origin 1995 and $\beta_{free}$ is the exponent with free origin $t_{0}$; $\tilde\beta$ is the scale-free exponent (origin 1995). The primary analysis uses start 2000 (half coverage).}\label{tab:window}
\begin{tabular}{rrrrrrr}
\toprule
Start & $N_{p}$ & $\tau_{2}$ (yr) & $R^{2}$ & $\beta_{1995}$ & $\beta_{free}$ & $\tilde\beta$ \\
\midrule
1999 & 13 & 5.9 & 0.991 & 0.42 & 0.31 & 0.03 \\
\textbf{2000} & \textbf{14} & \textbf{7.0} & \textbf{0.995} & \textbf{0.40} & \textbf{0.31} & \textbf{0.03} \\
2002 & 15 & 7.9 & 0.995 & 0.39 & 0.27 & 0.02 \\
2005 & 20 & 10.0 & 0.996 & 0.40 & 0.28 & $-0.03$ \\
2008 & 21 & 14.5 & 0.999 & 0.38 & 0.39 & $-0.03$ \\
2011 & 28 & 10.2 & 0.997 & 0.43 & 0.25 & $-0.03$ \\
\bottomrule
\end{tabular}
\end{table}

\section{Data}\label{sec:3}

\subsection{ADS citation network}\label{sec:3.1}

The primary data source is the Astrophysics Data System (ADS) bulk citation file, downloaded in June 2026 (snapshot identifier: ads\_citations\_2026-06). The file contains approximately 365 million rows, each representing one citation edge: the cited paper in column 1 and the citing paper in column 2, identified by their ADS bibcodes. It holds the entire ADS citation network, including citations outside the time frame of this project and rows involving non-refereed records. Paper years are encoded in characters 0--3 of the ADS bibcode.

We filter the bulk file to retain only rows where the cited paper is a member of our seed set and the citing bibcode year falls within 1996--2025. No restriction is placed on the type of the citing record, so citing papers include refereed articles as well as conference proceedings, theses, and preprints. The year 1996 is chosen as the start of reliable electronic coverage in ADS.

\subsection{Seed set}\label{sec:3.2}

The seed set comprises eight refereed papers spanning the PN morphology literature from 1978 to 2009, covering four intellectual sub-themes: (1) the interacting stellar winds shaping mechanism, (2) observational morphological classification, (3) collimated outflows and jets as the primary shaping agent, and (4) binary central stars. The seed set is listed in Table~\ref{tab:seed}. The seeds were selected, following the logic of Small's (1974) six particle-physics papers, as a small set (6--15 papers) of highly mutually co-cited papers in the specialty, with the additional requirement that each keeps a reasonable citation rate throughout the analysis period. The selection is purposive and not a random or exhaustive sample of the literature, and it favors papers that are already co-cited. 
All results are therefore conditional on this set; the leave-one-out analysis of Section~\ref{sec:2.9} shows how they respond to its composition.

\begingroup\small
\begin{longtable}[]{@{}
  >{\raggedright\arraybackslash}p{(\columnwidth - 10\tabcolsep) * \real{0.2350}}
  >{\raggedright\arraybackslash}p{(\columnwidth - 10\tabcolsep) * \real{0.1923}}
  >{\raggedright\arraybackslash}p{(\columnwidth - 10\tabcolsep) * \real{0.0641}}
  >{\raggedright\arraybackslash}p{(\columnwidth - 10\tabcolsep) * \real{0.0641}}
  >{\raggedright\arraybackslash}p{(\columnwidth - 10\tabcolsep) * \real{0.0748}}
  >{\raggedright\arraybackslash}p{(\columnwidth - 10\tabcolsep) * \real{0.3697}}@{}}
\caption{Seed set of eight planetary nebula morphology papers.}\label{tab:seed} \\
\toprule\noalign{}
\textbf{Bibcode} & \textbf{Authors} & \textbf{Year} & \textbf{Cites} & \textbf{Post-2015} & \textbf{Sub-theme}  \\
\midrule\noalign{}
\endfirsthead
\toprule\noalign{}
\textbf{Bibcode} & \textbf{Authors} & \textbf{Year} & \textbf{Cites} & \textbf{Post-2015} & \textbf{Sub-theme}  \\
\midrule\noalign{}
\endhead
\bottomrule\noalign{}
\endlastfoot
1978ApJ...219L.125K & Kwok, Purton \& Fitzgerald & 1978 & 451 & 113 & Shaping / ISW model  \\
1987AJ.....94..671B & Balick & 1987 & 517 & 119 & Morphology / classification  \\
1990ApJ...355..568B & Bond \& Livio & 1990 & 203 & 25 & Binarity  \\
1992A\&AS...96...23S & Schwarz, Corradi \& Melnick & 1992 & 282 & 41 & Morphology / catalog  \\
1994ApJ...421..219S & Soker \& Livio & 1994 & 211 & 47 & Shaping / jets / theory  \\
1998AJ....116.1357S & Sahai \& Trauger & 1998 & 458 & 141 & Morphology / jets / HST  \\
2002ARA\&A..40..439B & Balick \& Frank & 2002 & 664 & 264 & Shaping / review  \\
2009PASP..121..316D & De Marco & 2009 & 369 & 163 & Binarity / review  \\
\end{longtable}
\endgroup

\emph{Note: ``Cites'' is the number of citation edges to the seed paper from citing records (refereed or not) published 1996--2025 (total 3,155 edges from 1,950 distinct citing papers, since one citing paper can cite several seeds); ``Post-2015'' counts those with citing year 2016--2025. These counts are reproducible from the deposited edge file.}

\subsection{Preprocessing}\label{sec:3.3}

We process the bulk citation file in a single streaming pass (Algorithm A, Appendix A). For each citing paper $p$, we identify the set $R$ of seed papers it cites. From R we increment citation counts for each $i$ $\in$ R, co-citation counts for each pair ($i$,$j$) $\subseteq$ R, tri-citation counts for each triple ($i$,$j$,$k$) $\subseteq$ R, and quad-citation counts for each quadruple ($i$,$j$,$k$,$l$) $\subseteq$ R. This single-pass approach ensures all higher-order counts are consistent with the same underlying set of citing papers. Filtering produces 3,155 citation edges (rows) covering 30 annual epochs; since a paper citing $k$ seed papers contributes $k$ edges, the edge count exceeds the citing-paper count whenever a paper cites more than one seed. ``Annual citations'' in Table~\ref{tab:stats} is the sum of citation edges per year, equal to the total edge count.

A minimum co-citation threshold of $c^{\mathrm{min}} = 5$ is applied at analysis time. All 28 possible pairs reach the geometric validity threshold ($C_{ij}(t) \geq 5$) by 2011, consistent with the 28/28 valid pairs shown in Table~\ref{tab:stats} from 2011 onward. Under the weaker definition $C_{ij}(t) \geq 1$, all 28 pairs are observed at least once by 2010.

\begingroup\small
\begin{longtable}[]{@{}
  >{\raggedright\arraybackslash}p{(\columnwidth - 10\tabcolsep) * \real{0.1077}}
  >{\raggedright\arraybackslash}p{(\columnwidth - 10\tabcolsep) * \real{0.1794}}
  >{\raggedright\arraybackslash}p{(\columnwidth - 10\tabcolsep) * \real{0.1507}}
  >{\raggedright\arraybackslash}p{(\columnwidth - 10\tabcolsep) * \real{0.1794}}
  >{\raggedright\arraybackslash}p{(\columnwidth - 10\tabcolsep) * \real{0.1435}}
  >{\raggedright\arraybackslash}p{(\columnwidth - 10\tabcolsep) * \real{0.2392}}@{}}
\caption{Annual dataset statistics for the PN morphology seed set, 1996--2025.}\label{tab:stats} \\
\toprule\noalign{}
\textbf{Year} & \textbf{Citing papers} & \textbf{Valid pairs} & \textbf{Valid triples} & \textbf{Valid quads} & \textbf{Annual citations}  \\
\midrule\noalign{}
\endfirsthead
\toprule\noalign{}
\textbf{Year} & \textbf{Citing papers} & \textbf{Valid pairs} & \textbf{Valid triples} & \textbf{Valid quads} & \textbf{Annual citations}  \\
\midrule\noalign{}
\endhead
\bottomrule\noalign{}
\endlastfoot
1996 & 59 & 3 & 0 & 0 & 88  \\
1997 & 76 & 8 & 5 & 1 & 115  \\
1998 & 62 & 8 & 5 & 1 & 90  \\
1999 & 64 & 13 & 13 & 6 & 116  \\
2000 & 95 & 14 & 16 & 9 & 157  \\
2001 & 61 & 15 & 20 & 15 & 100  \\
2002 & 60 & 15 & 20 & 15 & 87  \\
2003 & 71 & 16 & 20 & 15 & 110  \\
2004 & 78 & 20 & 30 & 25 & 128  \\
2005 & 68 & 20 & 30 & 25 & 90  \\
2006 & 65 & 20 & 30 & 25 & 95  \\
2007 & 81 & 20 & 30 & 25 & 109  \\
2008 & 60 & 21 & 35 & 35 & 97  \\
2009 & 58 & 22 & 35 & 35 & 97  \\
2010 & 60 & 25 & 41 & 39 & 112  \\
2011 & 81 & 28 & 56 & 70 & 149  \\
2012 & 99 & 28 & 56 & 70 & 168  \\
2013 & 62 & 28 & 56 & 70 & 96  \\
2014 & 58 & 28 & 56 & 70 & 103  \\
2015 & 72 & 28 & 56 & 70 & 135  \\
2016 & 43 & 28 & 56 & 70 & 72  \\
2017 & 63 & 28 & 56 & 70 & 101  \\
2018 & 70 & 28 & 56 & 70 & 119  \\
2019 & 66 & 28 & 56 & 70 & 109  \\
2020 & 60 & 28 & 56 & 70 & 83  \\
2021 & 45 & 28 & 56 & 70 & 72  \\
2022 & 58 & 28 & 56 & 70 & 104  \\
2023 & 41 & 28 & 56 & 70 & 69  \\
2024 & 50 & 28 & 56 & 70 & 78  \\
2025 & 64 & 28 & 56 & 70 & 106  \\
1996--2025 & 1950 & 28 (max) & 56 (max) & 70 (max) & 3155  \\
\end{longtable}
\endgroup

\emph{Note: ``Annual citations'' is the count of citation edges (citing paper $\times$ cited seed paper); a paper citing $k$ seeds contributes $k$ edges. Valid pairs: $C_{ij}(t) \geq 5$ cumulative; valid triples: predicted area $\geq$ 0.1; valid quads: all six pairs valid and all four placements succeed (the number with positive overlap area depends on which circle is placed last and is reported in Section~\ref{sec:4.5}).}

\section{Results}\label{sec:4}

\begin{figure}[htbp]
\centering
\includegraphics[width=\linewidth]{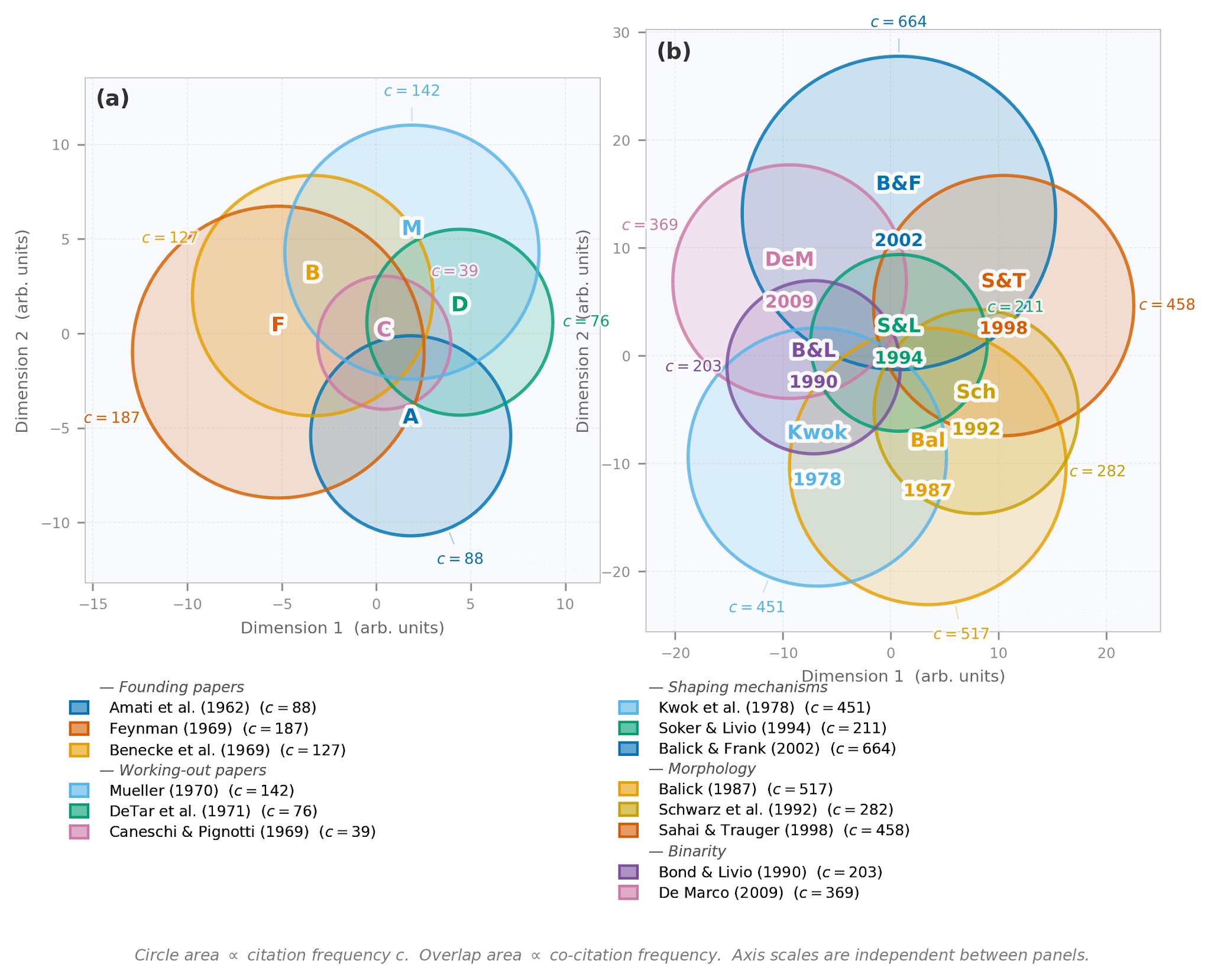}
\caption{Two-space configuration of the co-citation clusters derived from the circle model of \citet{small1974}. (a) The six particle physics papers of \citet{small1974}, using 1972 SCI data. Founding papers (Feynman F, Amati A, Benecke B) occupy the periphery; the consolidating paper Caneschi (C) sits near the center. (b) The eight PN morphology papers of this work, using ADS cumulative citations 1996--2025. The structural analogy holds: review papers (Balick \& Frank 2002, top) and founding observational papers (Balick 1987; Kwok et al. 1978, lower) form the outer framework, while \citet{soker1994} (S\&L) occupies the central position in the raw geometry, which is consistent with, but does not demonstrate, a bridging role between the shaping mechanism, observational morphology, and binarity sub-themes. Circle areas are proportional to citation counts; in the two-dimensional map the circle overlaps approximate, but do not exactly reproduce, the observed co-citation counts. Axis scales are independent between panels. The goodness of fit of the two-dimensional solution is reported in the text as Kruskal stress-1 (0.22 for panel b).}\label{fig:3}
\end{figure}

Figure~\ref{fig:3} shows the two-dimensional subject-space configuration of both seed clusters, derived from the circle model of \citet{small1974} via metric multidimensional scaling of the pairwise distance matrices. Panel (a) reproduces Small's original result for the particle physics cluster. Panel (b) shows the corresponding map for the PN morphology cluster, computed from cumulative ADS citations over 1996--2025. The two review articles \citep{balick2002,demarco2009} and the founding observational papers \citep{balick1987,kwok1978} occupy peripheral positions, while \citet{soker1994} occupies the most central position---consistent with the persistent centrality advantage identified in the temporal analysis (Section~\ref{sec:4.1}). The Kruskal stress-1 of the two-dimensional metric solution for panel (b) is 0.22 (best of 50 random starts), which is high by conventional standards (a three-dimensional solution gives 0.12): the circle-model distances cannot be embedded exactly in the plane, as the quad residual in Section~\ref{sec:4.5} also shows. The map should therefore be read as a qualitative summary of the relative positions of the papers.

\subsection{Geometric centrality}\label{sec:4.1}

\begin{figure}[htbp]
\centering
\includegraphics[width=\linewidth]{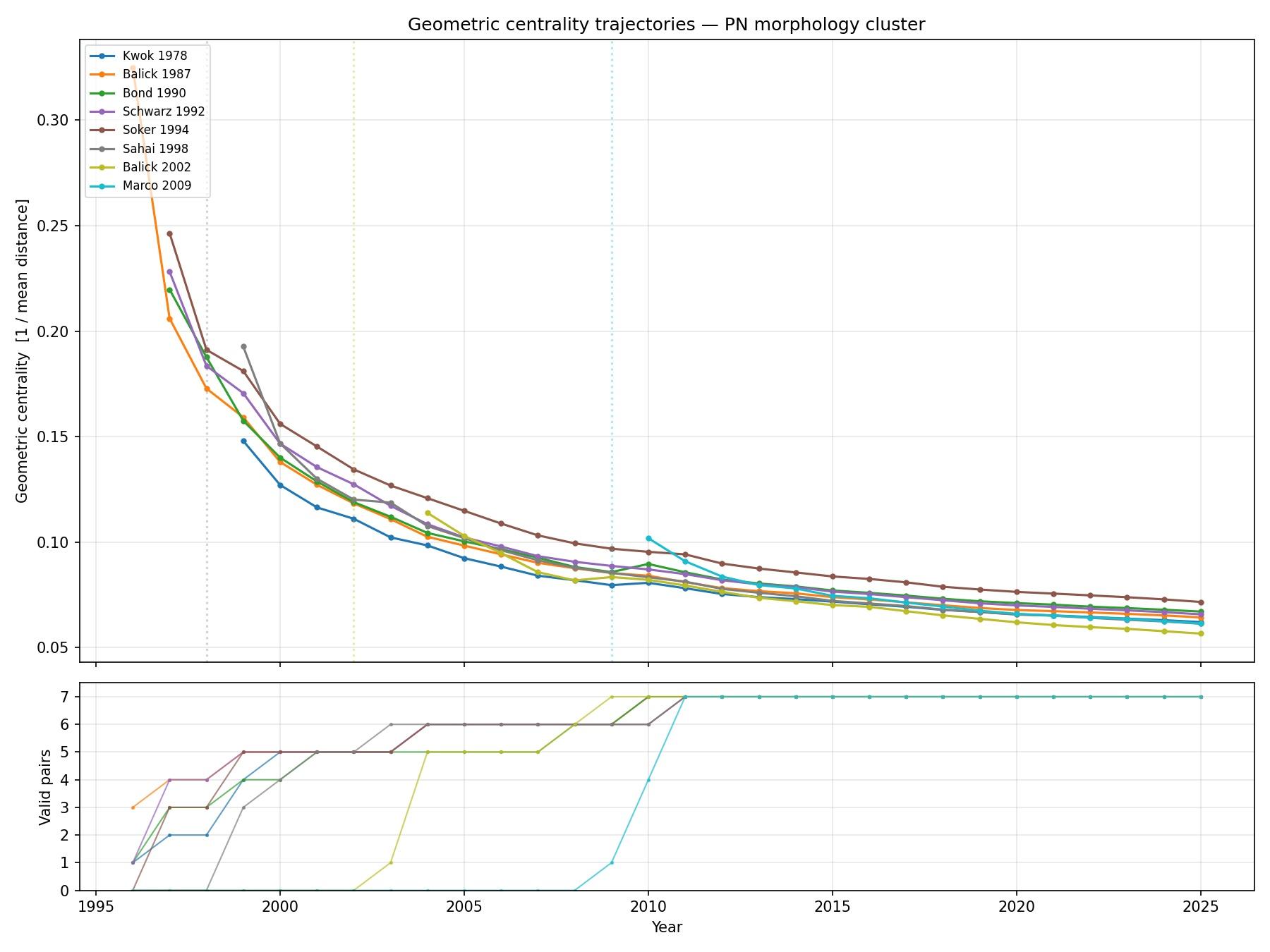}
\caption{Geometric centrality trajectories $\kappa_{i}(t)$ for the eight seed papers (upper panel) and number of valid pairs used per document per epoch (lower panel). Dashed vertical lines mark the publication years of the two review articles. All papers show declining raw centrality over the observation window; the raw centrality of \citet{soker1994} remains highest, but see Figure~\ref{fig:4b}.}\label{fig:4}
\end{figure}

\begin{figure}[htbp]
\centering
\includegraphics[width=\linewidth]{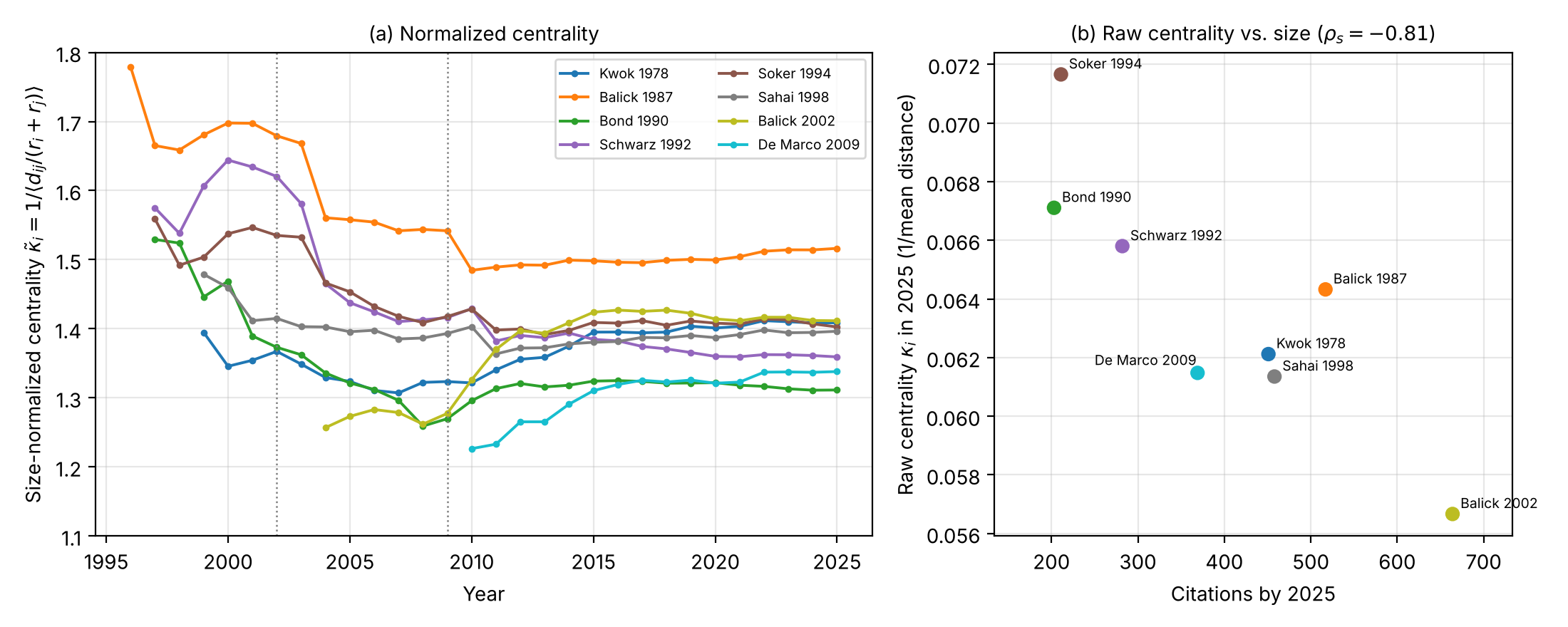}
\caption{Size-normalized centrality. (a) $\tilde\kappa_{i}(t) = 1/\langle d_{ij}/(r_{i}+r_{j})\rangle$ for the eight seed papers, averaged over the valid partners of each paper (at least three); dotted vertical lines mark the publication years of the two review articles. (b) Raw centrality $\kappa_{i}$ in 2025 against the citation count of each paper; the raw lead of \citet{soker1994} accompanies its small circle (Spearman $\rho = -0.81$).}\label{fig:4b}
\end{figure}

Figure~\ref{fig:4} shows the geometric centrality $\kappa_{i}(t)$ for each of the eight seed papers from 1996 to 2025. All papers show declining centrality over the observation window, as expected for an inverse-distance measure on circles whose areas grow with the counts (Section~\ref{sec:4.3}). Because $\kappa_{i}$ is not normalized for size, it is confounded with the size of the papers' circles, and Figure~\ref{fig:4b} therefore also shows a size-normalized centrality, $\tilde\kappa_{i} = 1/\langle d_{ij}/(r_{i}+r_{j})\rangle_{j}$, averaged over the same valid partners (at least three, as for $\kappa_{i}$).

In raw centrality, \citet{soker1994} occupies a persistently elevated position throughout the window and declines more slowly than any other paper. By 2025 its $\kappa_{i}$ is 0.072, compared with 0.057--0.067 for the other seven papers. This advantage is largely a size effect. \citet{soker1994} has the second-smallest circle of the eight papers (211 citations by 2025; the smallest is \citet{bond1990} with 203), and raw centrality is strongly negatively rank-correlated with citation count (Spearman $\rho = -0.81$ across the eight papers in 2025; Figure~\ref{fig:4b}b), as expected because distances scale with the radii. In size-normalized centrality (Figure~\ref{fig:4b}a) the advantage disappears: in 2025 the eight values span only 1.31--1.52 (a ratio of 1.16, against 1.26 for the raw values), and \citet{soker1994} is fourth, at 1.40, behind \citet{balick1987} (1.52, the highest throughout most of the window), \citet{balick2002} (1.41) and \citet{kwok1978} (1.41). Its raw lead therefore does not show a distinctive bridging position in the relative geometry.

\citet{demarco2009} enters the window with a high raw centrality ($\sim$0.10 in 2010) and declines, joining the main cluster by $\sim$2018. In normalized terms the two review papers enter at low centrality (1.26 for \citet{balick2002} in 2004 and 1.23 for \citet{demarco2009} in 2010, against a mean of 1.40 over the seven papers with defined centrality in 2004 and 1.36 over all eight in 2010) and move toward the cluster mean over roughly a decade (to 1.41 and 1.34 by 2025). New papers thus enter the geometry at the periphery relative to their size and approach the cluster slowly, which is a descriptive statement about the cumulative geometry and not evidence for a mechanism.

\subsection{Co-citation growth rate}\label{sec:4.2}

\begin{figure}[htbp]
\centering
\includegraphics[width=\linewidth]{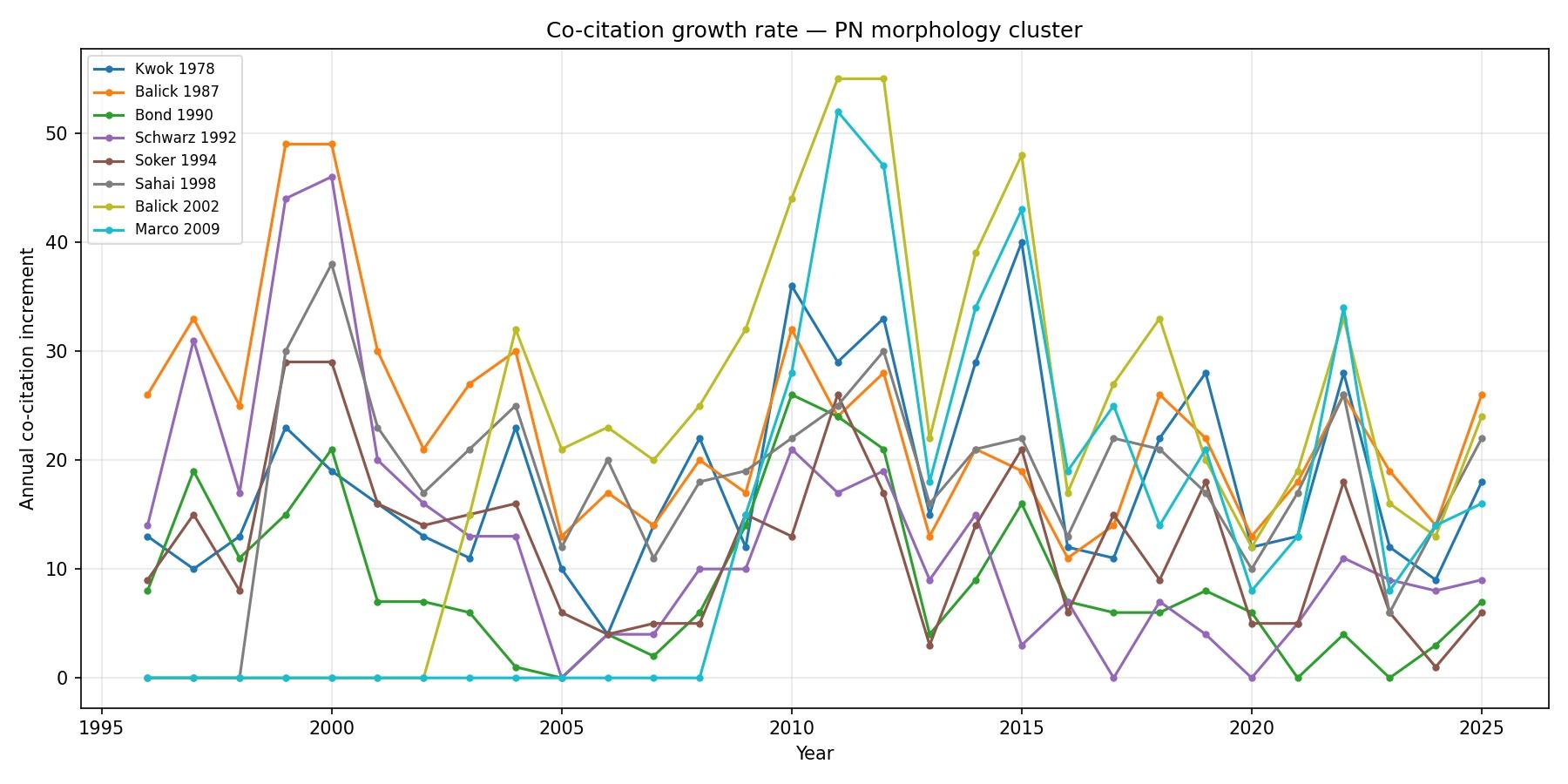}
\caption{Raw annual co-citation growth rate $G_{i}(t)$ for the eight seed papers. \citet{balick1987} dominates 1996--2001; \citet{balick2002} peaks around 2011--2012; \citet{demarco2009} shows a sharp post-publication spike followed by rapid decline.}\label{fig:5}
\end{figure}

Figure~\ref{fig:5} shows the raw annual co-citation growth rate $G_{i}(t)$. \citet{balick1987} dominates co-citation activity in 1996--2001 (growth rates 25--50 $yr^{-1}$). From $\sim$2003 onward, \citet{balick2002} takes over as the dominant co-citation driver, peaking around 2011--2012 at $\sim$55 $yr^{-1}$. \citet{demarco2009} shows a sharp spike immediately after publication followed by steep decline. \citet{soker1994} shows moderate, sustained growth throughout the window without a pronounced peak.

\begin{figure}[htbp]
\centering
\includegraphics[width=\linewidth]{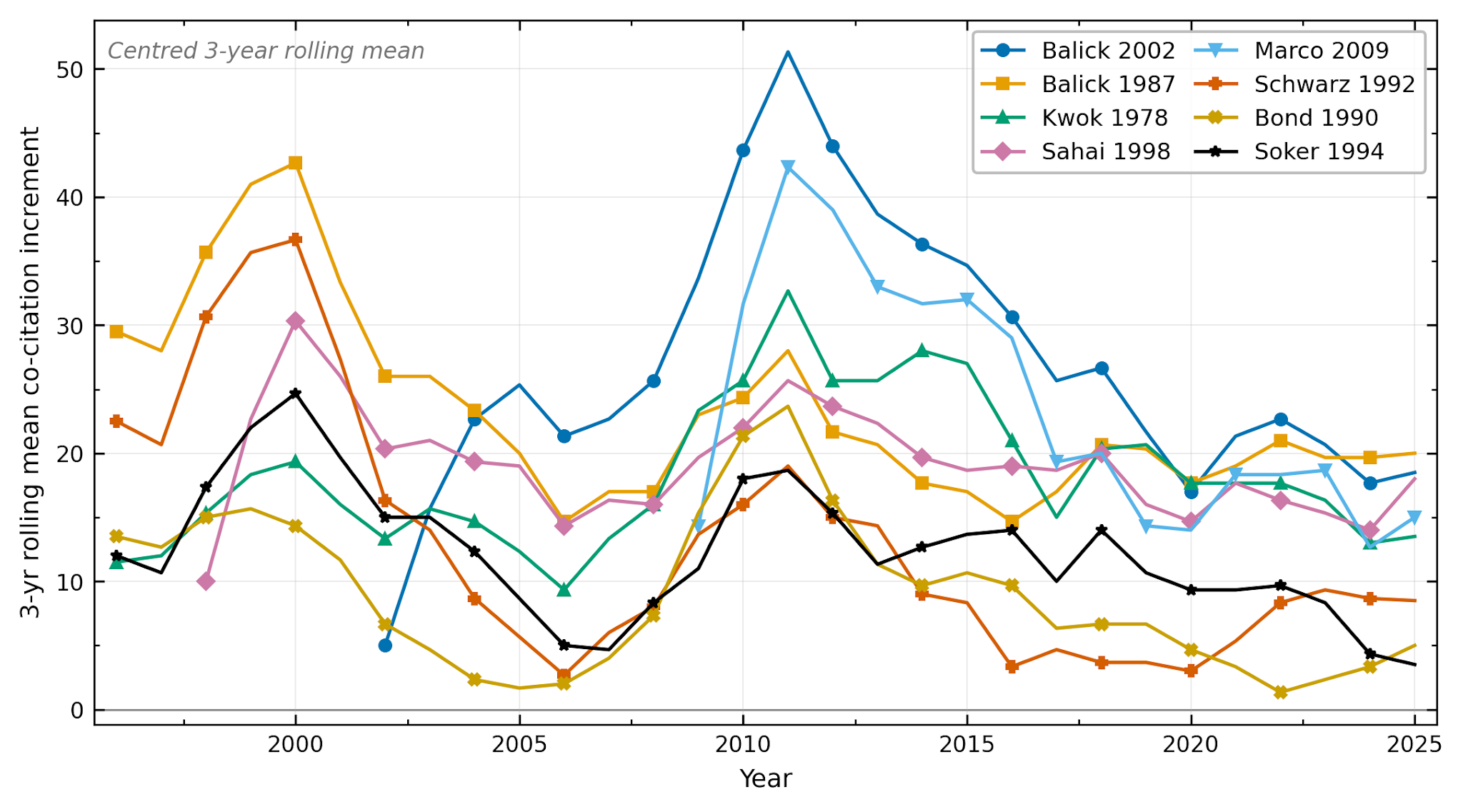}
\caption{Co-citation growth rate $G_{i}(t)$ for the eight seed papers, smoothed with a centered 3-year rolling mean. The three phases visible in Figure~\ref{fig:5} are clarified: \citet{balick1987} dominates 1996--2001; \citet{balick2002} peaks around 2010--2012; \citet{demarco2009} shows a sharp post-publication rise followed by rapid decline. \citet{soker1994} maintains a steady, moderate level throughout the window.}\label{fig:6}
\end{figure}

Figure~\ref{fig:6} shows the same data smoothed with a centered 3-year rolling mean, clarifying the three phases: \citet{balick1987} dominates 1996--2001; \citet{balick2002} peaks around 2010--2012; \citet{demarco2009} shows a sharp post-publication rise followed by rapid decline.

\subsection{Cluster cohesion and geometric scale growth}\label{sec:4.3}

\begin{figure}[htbp]
\centering
\includegraphics[width=\linewidth]{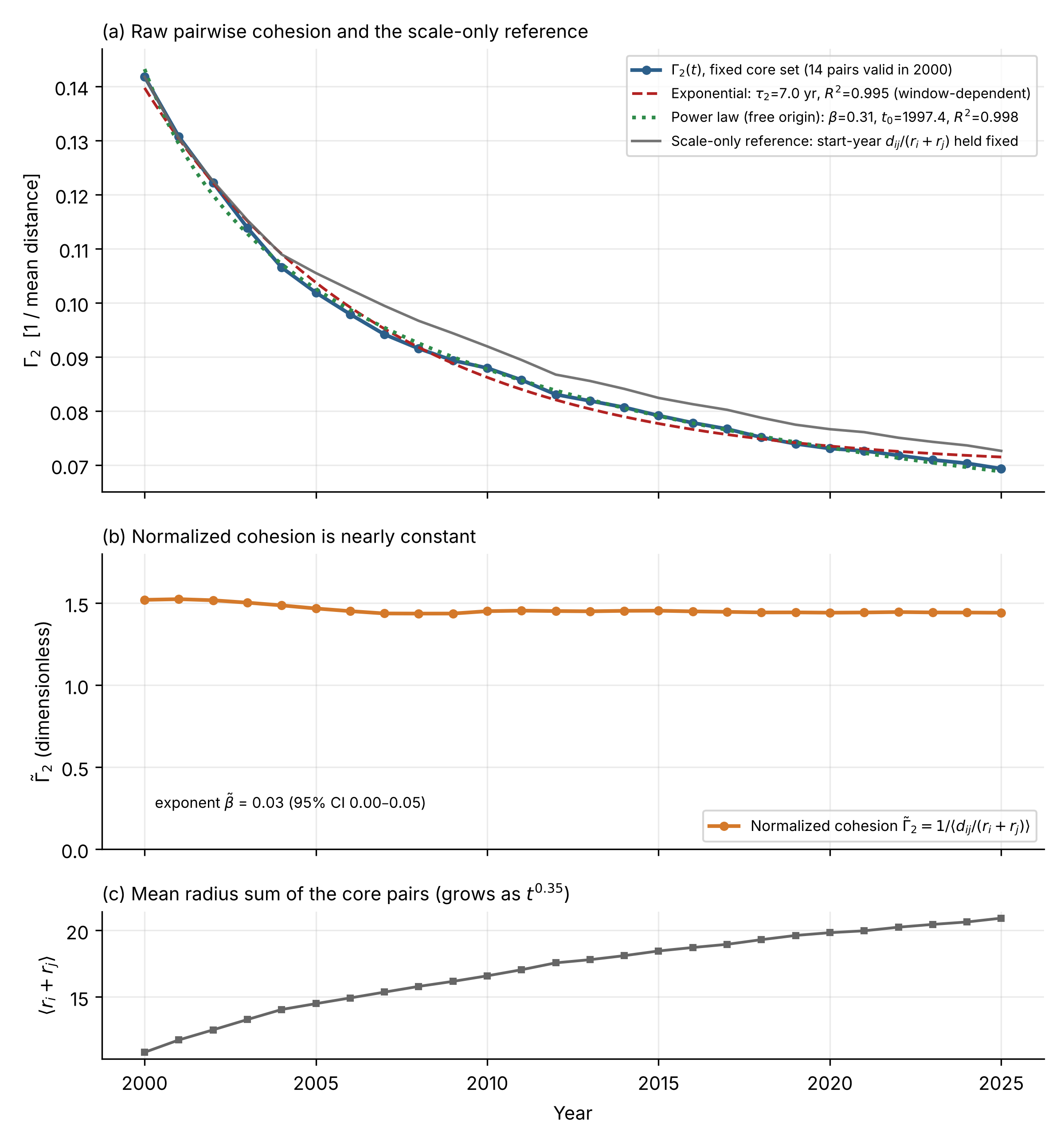}
\caption{Pairwise cohesion on the fixed core set of 14 pairs valid in 2000. (a) Raw $\Gamma_{2}(t)$ (blue) with the exponential fit (dashed red; $\tau_{2} = 7.0$ yr, $R^{2} = 0.995$), the power-law fit with free origin (dotted green; $\beta = 0.31$, $t_{0} = 1997.4$, $R^{2} = 0.998$), and the scale-only reference (gray), which holds each pair's normalized separation $d_{ij}/(r_{i}+r_{j})$ at its 2000 value and lets only the radii grow. (b) Normalized cohesion $\tilde\Gamma_{2} = 1/\langle d_{ij}/(r_{i}+r_{j})\rangle$. (c) Mean radius sum of the core pairs.}\label{fig:7}
\end{figure}

\emph{Raw cohesion.} Figure~\ref{fig:7}a shows the cohesion $\Gamma_{2}(t)$ on the fixed core of 14 pairs (six papers, start 2000; Section~\ref{sec:2.8}), on which it declines monotonically. A power law with free origin describes it very well:

\emph{$\Gamma_{2}(t) = 0.192\,(t - 1997.4)^{-0.309}$}

with $\beta = 0.31$ (95 \% CI [0.26, 0.33]; citing-document bootstrap, $n = 1000$, all resamples usable) and $R^{2} = 0.998$. With the origin fixed at 1995, $\beta = 0.40$ (95 \% CI [0.38, 0.45]; $R^{2} = 0.991$). The exponential form fits equally well over this window:

\emph{$\Gamma_{2}(t) = 0.070 \cdot \exp(-(t - 2000) / 6.95) + 0.070$}

with $\tau_{2} = 6.95$ yr (95 \% CI [5.5, 8.0] yr), asymptotic floor $c_{\infty } = 0.070$ and $R^{2} = 0.995$. Because $\tau_{2}$ grows with the start year of the fit (Table~\ref{tab:window}), it describes this window and is not a characteristic constant; the first epoch with all 28 pairs valid (2011) gives $\tau_{2} = 10.2$ yr and $\beta_{free} = 0.25$. Holding the core set and start year fixed gives narrower, conditional intervals ($\tau_{2}$ [6.5, 7.5], $\beta_{free}$ [0.29, 0.33], $\beta_{1995}$ [0.39, 0.42]; 702 usable resamples). Holding the entire 1996--2000 history fixed and resampling only 2001 onward, with no threshold rejection, gives similar conditional intervals ($\tau_{2}$ [6.5, 7.4], $\beta_{free}$ [0.29, 0.33], $\beta_{1995}$ [0.39, 0.41], $\tilde\beta$ [0.014, 0.044], normalized endpoint change $-7.0$ to $-3.3$\%; all 1000 resamples usable and all fits valid), so the narrower intervals are not solely attributable to the rejection of resamples. (The two conditional procedures have different estimands: their agreement is reassuring but does not show that threshold-based rejection introduces no distortion.) An earlier version of this analysis averaged $\Gamma_{2}$ over all pairs and placed pairs below $c^{min}$ at the tangent separation $r_{i}+r_{j}$, which gives $\tau_{2} \approx 5$ yr; we do not adopt it because the distance is undefined below the threshold.

\emph{Most of the decline is associated with scale growth.} Because circle areas equal citation counts, the cited papers' growth alone makes the distances grow (Section~\ref{sec:2.7}). Three results show that this accounts for most of the decline in raw $\Gamma_{2}$. First, the mean radius sum of the core pairs grows by $\ln(21.0/10.9) = 0.66$ in logarithmic units, against a logarithmic decline of 0.72 in $\Gamma_{2}$: mean radius growth accounts for 92\% of the endpoint logarithmic decline (95 \% CI [87, 98]\%; the remaining 8\% is the rise of the radius-weighted normalized separation $u^{w}$, by 6.0\% from 0.651 to 0.689; definition in Section~\ref{sec:2.7}). This is a descriptive decomposition, not a causal estimate. Second, the scale-only reference, which holds each pair's normalized separation at its 2000 value and lets only the radii grow, reproduces the raw cohesion with a maximum relative difference of 5.6\% (relative to the observed raw $\Gamma_{2}$, in 2009) and accounts for 94\% of the endpoint logarithmic decline (95 \% CI [88, 100]\%); for all 14 pairs at all 26 epochs the reference separations satisfy the partial-overlap condition $|r_{i}-r_{j}|/(r_{i}+r_{j}) \le u_{ij} \le 1$ (smallest margin 0.26), so the reference is a realizable circle configuration and not only an algebraic one; its power-law exponent is 0.37 at the origin 1995 (raw: 0.40) and 0.31 with a free origin (raw: 0.31). Third, the dimensionless cohesion $\tilde\Gamma_{2}$ falls from 1.52 to 1.44, a change of $-5.2$\% (95 \% CI $-9.7$ to $-0.9$\%) over 26 annual epochs spanning 25 years (Figure~\ref{fig:7}b), with fitted exponent $\tilde\beta = 0.030$ (95 \% CI [0.002, 0.054]); the per-pair normalized separations at the end of the window lie between 0.92 and 1.28 times their 2000 values (median 1.06; nine pairs increase, five decrease). The mean radius sum grows as $t^{0.35}$. The dominant temporal change in the cumulative geometry is therefore scale growth, and the aggregate normalized measure changes much less: by 5\% against a fall of about one half in the raw cohesion. This does not show that the relationships are stationary: the average can hide compensating changes of individual pairs, cumulative data retain memory of older citing behavior, and a flat cumulative curve cannot rule out changes in recent annual citing behavior. The 14 pairs are purposively selected by the half-coverage rule and involve six seeds, and the later reviews are not in the core. As a descriptive check on the choice of normalization, the mean per-pair cosine similarity $C_{ij}/\sqrt{C_{i}C_{j}}$ falls from 0.234 to 0.198 ($-15$\%) and the mean Jaccard index $C_{ij}/(C_{i}+C_{j}-C_{ij})$ from 0.128 to 0.107 ($-16$\%) over the same period. These measures differ from $\tilde\Gamma_{2}$ because the normalized distance depends on the radius ratio as well as on the overlap, so a small change of $\tilde\Gamma_{2}$ does not imply stable cosine or Jaccard similarity, and we do not treat any one of them as the uniquely correct metric \citep{vaneck2009}. What the analysis shows is that most of the roughly 50\% fall of raw cohesion is geometric, not that the relative citing behavior of the papers is unchanged.

\subsection{Tri-citation analysis: extending to three-paper clusters}\label{sec:4.4}

\subsubsection{Validation against \citet{small1974} Table 3}\label{sec:4.4.1}

Table~\ref{tab:small} compares our predicted triple-overlap areas against \citeauthor{small1974}'s~\citeyearpar{small1974} reported values for all $\binom{6}{3}$ = 20 triples in the particle physics seed set. For 19 of 20 triples our predictions agree with Small to within 5 \% (median absolute deviation 0.7 \%); total $\chi^{2}$ is 5.88 compared to Small's 5.55 (a descriptive summary of agreement: the triples share seeds and are not independent, so the sum is not referred to a $\chi^{2}$ distribution). The one exception is the ABF triple (our prediction 16.40 versus Small's 19.57, $-16$ \%), which may reflect differences in numerical procedure. This single outlier does not affect the overall validation.

\begingroup\small
\begin{longtable}[]{@{}
  >{\raggedright\arraybackslash}p{(\columnwidth - 10\tabcolsep) * \real{0.1077}}
  >{\raggedright\arraybackslash}p{(\columnwidth - 10\tabcolsep) * \real{0.1507}}
  >{\raggedright\arraybackslash}p{(\columnwidth - 10\tabcolsep) * \real{0.2153}}
  >{\raggedright\arraybackslash}p{(\columnwidth - 10\tabcolsep) * \real{0.2153}}
  >{\raggedright\arraybackslash}p{(\columnwidth - 10\tabcolsep) * \real{0.1555}}
  >{\raggedright\arraybackslash}p{(\columnwidth - 10\tabcolsep) * \real{0.1555}}@{}}
\caption{Circle model: predicted and observed tri-citation counts for the six particle physics papers of \citet{small1974}. * ABF outlier discussed in text.}\label{tab:small} \\
\toprule\noalign{}
\textbf{Triple} & \textbf{Observed} & \textbf{\citet{small1974} pred.} & \textbf{This work pred.} & \textbf{$\chi^{2}$ Small} & \textbf{$\chi^{2}$ ours}  \\
\midrule\noalign{}
\endfirsthead
\toprule\noalign{}
\textbf{Triple} & \textbf{Observed} & \textbf{\citet{small1974} pred.} & \textbf{This work pred.} & \textbf{$\chi^{2}$ Small} & \textbf{$\chi^{2}$ ours}  \\
\midrule\noalign{}
\endhead
\bottomrule\noalign{}
\endlastfoot
BFM & 41 & 39.81 & 39.64 & 0.036 & 0.046  \\
BCF & 24 & 22.60 & 22.45 & 0.087 & 0.107  \\
BDF & 19 & 16.25 & 16.14 & 0.47 & 0.507  \\
ABF* & 18 & 19.57 & 16.40 & 0.13 & 0.158  \\
DFM & 18 & 18.62 & 18.90 & 0.021 & 0.043  \\
CFM & 17 & 16.31 & 16.27 & 0.029 & 0.033  \\
BCM & 16 & 16.94 & 16.83 & 0.052 & 0.041  \\
BDM & 15 & 17.07 & 17.25 & 0.25 & 0.293  \\
CDF & 14 & 11.97 & 11.99 & 0.34 & 0.338  \\
AFM & 13 & 12.13 & 12.18 & 0.062 & 0.055  \\
BCD & 13 & 11.27 & 11.15 & 0.27 & 0.309  \\
CDM & 11 & 13.65 & 13.70 & 0.51 & 0.532  \\
ABM & 9 & 11.37 & 11.45 & 0.49 & 0.526  \\
ADM & 8 & 9.72 & 9.86 & 0.30 & 0.352  \\
ACF & 7 & 6.96 & 6.86 & 0.00 & 0.003  \\
ABC & 7 & 6.60 & 6.34 & 0.024 & 0.069  \\
ACM & 6 & 5.86 & 5.87 & 0.003 & 0.003  \\
ADF & 5 & 6.31 & 6.40 & 0.27 & 0.307  \\
ABD & 3 & 4.94 & 4.97 & 0.76 & 0.780  \\
ACD & 2 & 4.56 & 4.49 & 1.44 & 1.381  \\
\end{longtable}
\endgroup

\emph{Note: Total $\chi^{2}$: \citet{small1974} = 5.55; this work = 5.88.}

\subsubsection{PN morphology: tri-citation time series}\label{sec:4.4.2}

\begin{figure}[htbp]
\centering
\includegraphics[width=\linewidth]{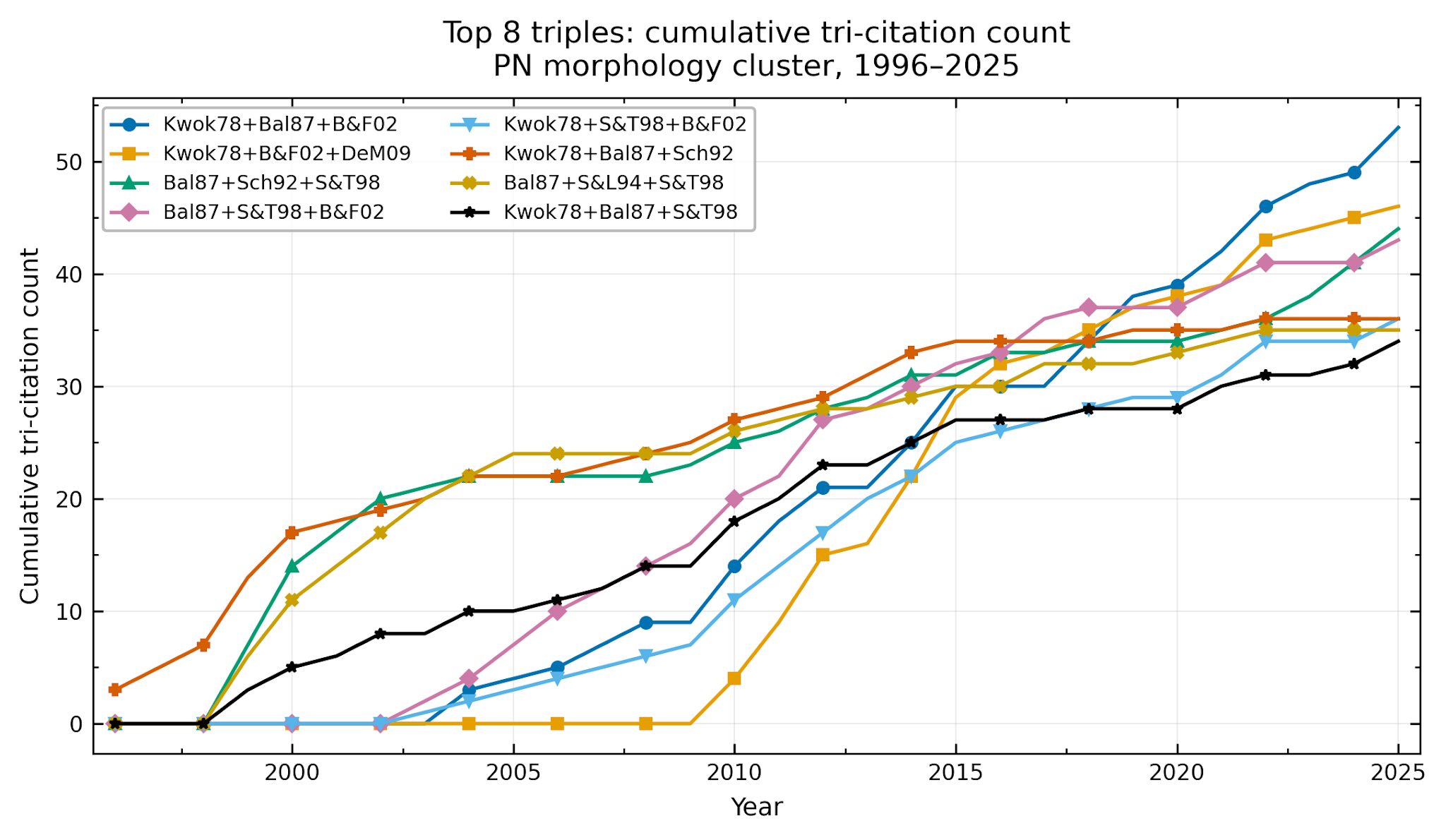}
\caption{Cumulative tri-citation count for the eight most-cited triples in the PN morphology cluster, 1996--2025. The dominant triple shifts from the morphology core in the late 1990s to ISW--review combinations from 2004 onward and to binarity-review triples after 2009.}\label{fig:8}
\end{figure}

For the PN morphology seed set, $\binom{8}{3}$ = 56 triples are possible, and all 56 are observed at least once. We treat the circle model as a \emph{reconstruction} of tri-citation counts from lower-order information: triple-overlap areas are computed from the single and pairwise counts and the geometry alone, with no free parameters, and compared with the observed counts of citing papers that cite all three seeds (2025 epoch). Table~\ref{tab:tribase} compares it with four baselines built from the same lower-order counts, with the population size $N$ where required (the circle model and the bounds midpoint do not use $N$): the midpoint of the Fr\'echet bounds on $|A\cap B\cap C|$ (lower bound $\max\{0, c_{ij}+c_{ik}-c_{i}, c_{ij}+c_{jk}-c_{j}, c_{ik}+c_{jk}-c_{k}\}$, upper bound $\min\{c_{ij}, c_{ik}, c_{jk}\}$, and, for known $N$, $N-c_{i}-c_{j}-c_{k}+c_{ij}+c_{ik}+c_{jk}$, which is never binding here); a \emph{local} maximum-entropy $2\times 2\times 2$ table with no three-way interaction, fitted to the three pairwise margins of the triple by iterative proportional fitting \citep{deming1940} from uniform cells (tolerance $10^{-10}$ in counts; the largest margin error after fitting is $10^{-10}$ and all 56 fits converge); the Kirkwood superposition $N c_{ij}c_{ik}c_{jk}/(c_ic_jc_k)$; and independence $c_{i}c_{j}c_{k}/N^{2}$. $N = 1950$ is the number of distinct citing papers that cite at least one of the eight seeds, so the probabilistic baselines condition on citing at least one seed; a different reference population would change them, but not the geometric model. The local model is fitted to each triple separately. As a stronger comparator we also fitted a \emph{global} maximum-entropy model, the approach of \citet{schneidman2006} to reconstructing joint occurrence patterns from pairwise statistics: a distribution over the 255 nonempty binary vectors of the eight seeds (a citing paper cites a subset of the seeds; the all-zero cell is structurally empty because every paper in $N$ cites at least one seed), with no interactions beyond second order, fitted by iterative proportional fitting to all eight single and 28 pairwise counts (tolerance $10^{-9}$ in counts; converged in 50 sweeps, largest margin error $2\times 10^{-13}$). It uses the other five seeds and enforces joint consistency of the margins, and its 56 triple predictions all lie inside the Fr\'echet bounds. It is a better predictor than the circle model on error (Table~\ref{tab:tribase}: RMSE 3.5 against 4.2, $R^{2} = 0.91$ against $0.87$, mean bias $+0.8$ against $-2.3$), with an essentially equal correlation ($r = 0.957$ against $0.955$, Spearman 0.935 against 0.934). The two sets of errors are strongly correlated ($r = 0.97$, and the global model is closer to the observed count for 29 of 56 triples), so the models mostly err on the same triples. The circle model therefore does not beat the best lower-order baseline; it is competitive with it while using, for each triple, only its three pairs and its singles, no population size and no fitted interaction terms, and it has a geometric interpretation. We make no claim about maximum-entropy approaches in general. Against the local baselines the circle model has the highest correlation (Pearson $r = 0.955$, Spearman $\rho = 0.934$) and by far the smallest error (RMSE 4.2 against 10.5 for the local maximum-entropy table; errors are prediction minus observed), but not against the global model. The maximum-entropy and Kirkwood baselines (related lower-order reconstructions, but not identical models, since the Kirkwood superposition approximation is not the maximum-entropy solution with no three-way interaction) correlate well with the observed counts ($r \approx 0.90$) but systematically underestimate them (mean bias $-8.6$ citations), so the observed counts are more clustered than these no-three-way-interaction models predict. The pairwise margins by themselves permit a range of triple counts (the Fr\'echet bounds have a mean width of 42 citations), and these results do not show that triple counts are determined by pairwise information. Here $R^{2}$ is computed against the identity line ($1 - \mathrm{SSE}/\mathrm{SST}$, 0.874), which is lower than the squared Pearson correlation (0.912) because of the model's small mean bias ($-2.3$ citations) and slope differences; observed counts and all circle-model predictions lie within the Fr\'echet bounds. The 56 triples overlap (each seed enters 21 of them), so the errors are not independent and we attach no significance tests to these comparisons.

\begin{table}[htbp]
\centering\small
\caption{Reconstruction of the 56 observed tri-citation counts (2025) from single and pairwise counts. $n = 56$ triples for every predictor; $R^{2}$ is against the identity line (observed = predicted); RMSE and MAE in citations; bias is the mean of prediction minus observed. The global maximum-entropy model is fitted to all eight single and 28 pairwise counts and the local model only to the three pairs of each triple; both use $N$.}\label{tab:tribase}
\begin{tabular}{lrrrrr}
\toprule
Predictor & Pearson $r$ & $R^{2}$ & RMSE & MAE & Bias \\
\midrule
Circle model & 0.955 & 0.87 & 4.2 & 3.2 & $-2.3$ \\
Fr\'echet-bounds midpoint & 0.852 & 0.69 & 6.6 & 5.4 & $+1.8$ \\
Local maximum entropy (pairwise margins) & 0.899 & 0.20 & 10.5 & 8.7 & $-8.6$ \\
Global maximum entropy (8 seeds, 28 pairs) & 0.957 & 0.91 & 3.5 & 3.0 & $+0.8$ \\
Kirkwood superposition & 0.895 & 0.21 & 10.5 & 8.6 & $-8.6$ \\
Independence & 0.685 & 0.35 & 9.5 & 7.5 & $-4.0$ \\
\bottomrule
\end{tabular}
\end{table}

\begin{figure}[htbp]
\centering
\includegraphics[width=\linewidth]{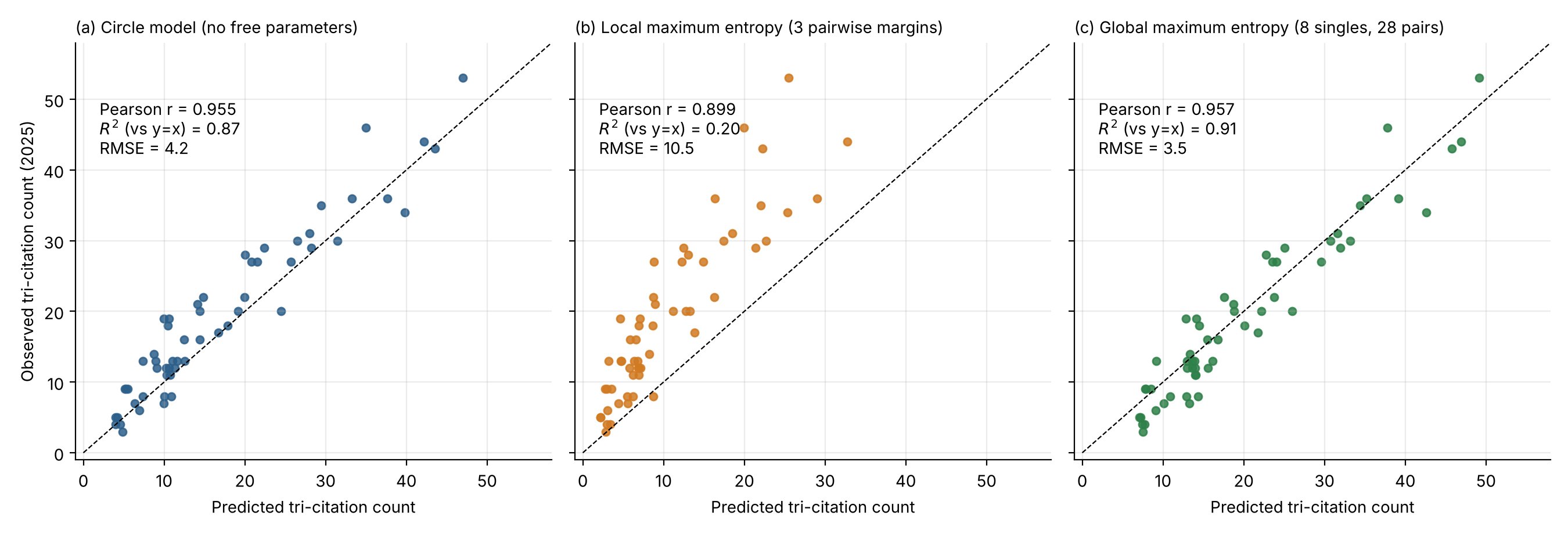}
\caption{Observed versus predicted tri-citation counts for all 56 triples in the PN morphology cluster, cumulative 1996--2025. (a) Predicted values are triple-overlap areas from the circle model at the 2025 cumulative epoch. (b) The local maximum-entropy baseline, fitted to the three pairwise margins of each triple. (c) The global maximum-entropy model, fitted to all eight single and 28 pairwise counts. Observed values are counts of citing papers referencing all three seeds; the dashed line is observed = predicted, and all panels share the same axis limits.}\label{fig:9}
\end{figure}

\begin{table}[htbp]
\centering\small
\caption{Reconstruction of the 56 tri-citation counts at four cumulative epochs (all 28 pairs are valid from 2011). For each model: RMSE in citations, relative RMSE (RMSE divided by the mean observed triple count) and $R^{2}$ against the identity line. $N$ is the number of distinct citing papers up to the epoch that cite at least one seed. The ranking is the same at all 15 epochs 2011--2025 (results for every epoch are in the data record); this is a within-specialty robustness check on one cumulative series, not an independent validation.}\label{tab:epochs}
\begin{tabular}{rrrrrrrrrrr}
\toprule
 & & \multicolumn{3}{c}{Circle model} & \multicolumn{3}{c}{Local max.\ entropy} & \multicolumn{3}{c}{Global max.\ entropy} \\
\cmidrule(lr){3-5}\cmidrule(lr){6-8}\cmidrule(lr){9-11}
Epoch & $N$ & RMSE & rel. & $R^{2}$ & RMSE & rel. & $R^{2}$ & RMSE & rel. & $R^{2}$ \\
\midrule
2011 & 1,099 & 2.5 & 0.26 & 0.88 & 5.5 & 0.57 & 0.42 & 1.8 & 0.19 & 0.94 \\
2015 & 1,390 & 3.7 & 0.26 & 0.81 & 7.9 & 0.56 & 0.14 & 2.8 & 0.20 & 0.89 \\
2020 & 1,692 & 4.0 & 0.24 & 0.83 & 9.1 & 0.55 & 0.12 & 3.3 & 0.20 & 0.88 \\
2025 & 1,950 & 4.2 & 0.22 & 0.87 & 10.5 & 0.55 & 0.20 & 3.5 & 0.18 & 0.91 \\
\bottomrule
\end{tabular}
\end{table}

The ordering of the models does not depend on the epoch. At each of the 15 epochs from 2011 to 2025 the global maximum-entropy model has the smallest error and the local model the largest, and the circle model lies between them (Table~\ref{tab:epochs}); its relative error falls from 0.26 to 0.22 of the mean observed triple count, while its $R^{2}$ ranges from 0.80 to 0.88. The absolute RMSE of all models grows with the counts, so the relative error is the more informative measure over time. The gap between the circle model and the global model stays at about 0.7--0.9 citations (0.03--0.07 in relative error).

\subsubsection{Triple mean-overlap attenuation $\Omega_{3}(t)$}\label{sec:4.4.3}

\begin{figure}[htbp]
\centering
\includegraphics[width=\linewidth]{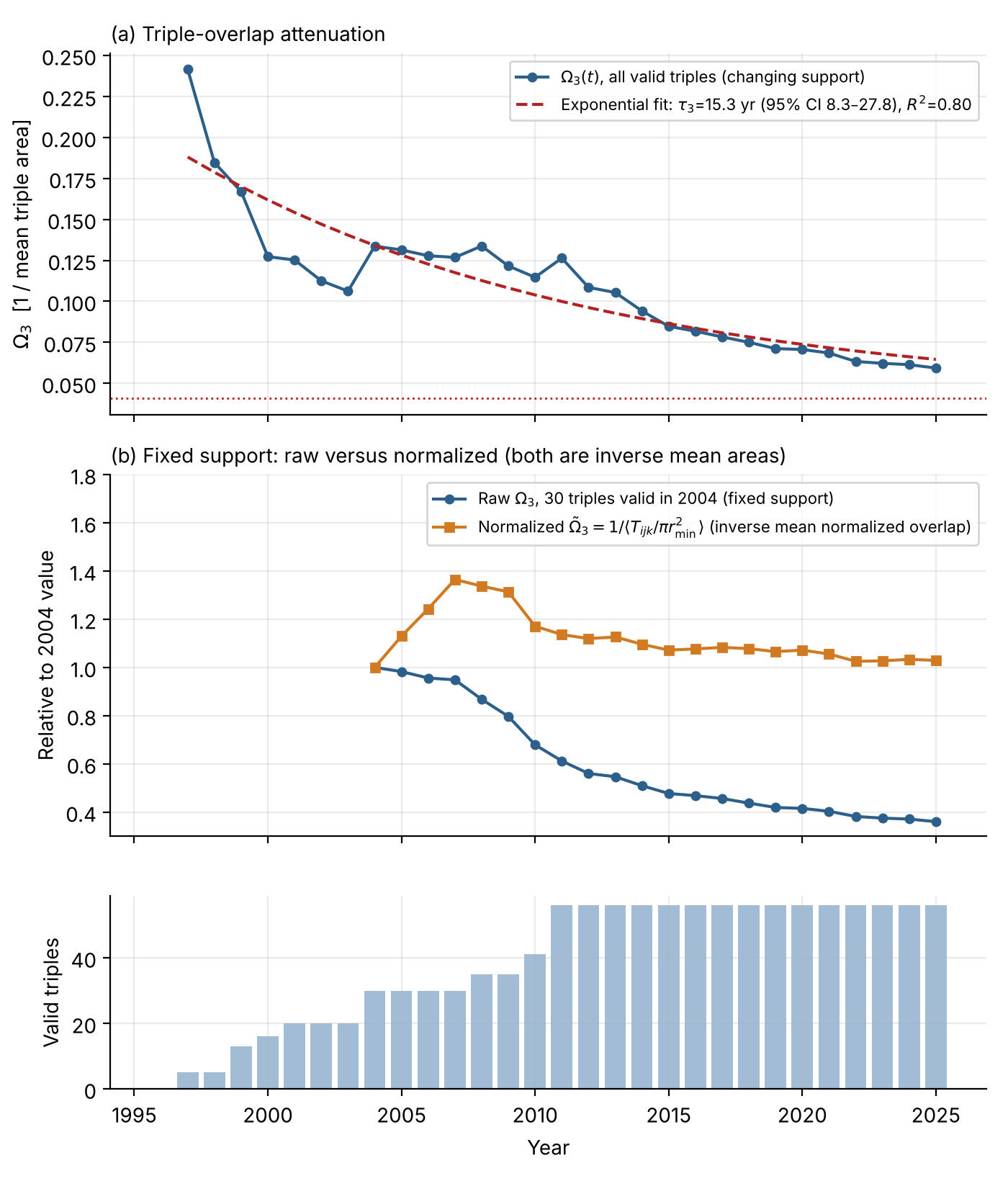}
\caption{Triple-overlap attenuation $\Omega_{3}(t)$ (blue) with exponential decay fit (dashed red) and asymptotic floor (dotted). The lower panel shows the number of valid triples at each epoch. (a) Fit of the exponential form to all valid triples: $\tau_{3} = 15.3$ yr, $R^{2} = 0.802$. (b) The 30 triples valid in 2004 (fixed support): raw $\Omega_{3}$ and the normalized $\tilde\Omega_{3} = 1/\langle T_{ijk}/\pi r_{\min}^{2}\rangle$, both inverse mean areas, relative to their 2004 values.}\label{fig:10}
\end{figure}

We define the mean triple-overlap attenuation $\Omega_{3}(t) = 1 / \langle  T_{ijk}(t)\rangle$, where the mean is taken over all triples with predicted area above the threshold $T^{min} = 0.1$. As noted in Section~\ref{sec:2.7}, $\Omega_{3}$ has units of 1/area, distinct from the pairwise cohesion $\Gamma_{2}$ (units: 1/length); the two metrics are not directly comparable in magnitude but both follow exponential decay models and yield interpretable timescales. Figure~\ref{fig:10} shows $\Omega_{3}(t)$ together with the exponential decay fit:

\emph{$\Omega_{3}(t) = 0.147 \cdot \exp(-(t - t_{0}) / 15.3\ \mathrm{yr}) + 0.041$, with $t_{0} = 1997$ (the first epoch with a defined $\Omega_{3}$)}

with $\tau_{3} = 15.3$ yr (95 \% CI [8.3, 27.8] yr; approximate residual-resampling bootstrap, $n = 2000$, conditional on the fitted curve) and $R^{2} = 0.802$. $\tau_{3}$ is substantially more sensitive to the co-citation threshold $c^{min}$ than $\tau_{2}$: across the $3\times 3$ sensitivity grid, $\tau_{2}$ ranges from 4.0 to 8.9 yr while $\tau_{3}$ ranges from 4 to \textgreater{} 50 yr, reflecting the geometric amplification of threshold sensitivity at higher order. The comparison of $\tau_{3}$ with $\tau_{2}$ should not be read as a difference in dynamics. The two metrics have different units, the set of valid triples grows from 5 in 1997 to 56 in 2011, and the exponential form is a poor description of a power-law-like decline fitted with a floor over different supports. A cleaner view fixes the support: the 30 triples valid in 2004 remain valid thereafter, and for them raw $\Omega_{3}$ declines as a power law of exponent 0.96 at the origin 1995 ($R^{2} = 0.958$; the free-origin fit is unstable, with exponent 1.7), qualitatively compatible with area scaling (Section~S1.3), but not a clean test, since the mean area of the smallest circles of these triples grows with exponent 0.76 and the pairwise fit on the same window gives 0.35, whereas the scale-free $\tilde\Omega_{3}$ is not a power law at all: it rises by about 35\% until 2007 and then falls back to roughly its 2004 level (fitted exponent 0.14, $R^{2} = 0.34$; Figure~\ref{fig:10}b). The triple-order normalized overlap thus changed during 2004--2010 on this support, while the pairwise normalized separation did not. From 2011 to 2025, $\tilde\Omega_{3}$ falls by about 9\% (a 9.9\% increase of the mean normalized triple overlap) while $\tilde\Gamma_{2}$ is unchanged. The asymptotic floor $c_{\infty } = 0.041$ is a property of the fitted form and should not be interpreted as a residual structure.

\subsection{Quadruple structure}\label{sec:4.5}

\begin{figure}[htbp]
\centering
\includegraphics[width=\linewidth]{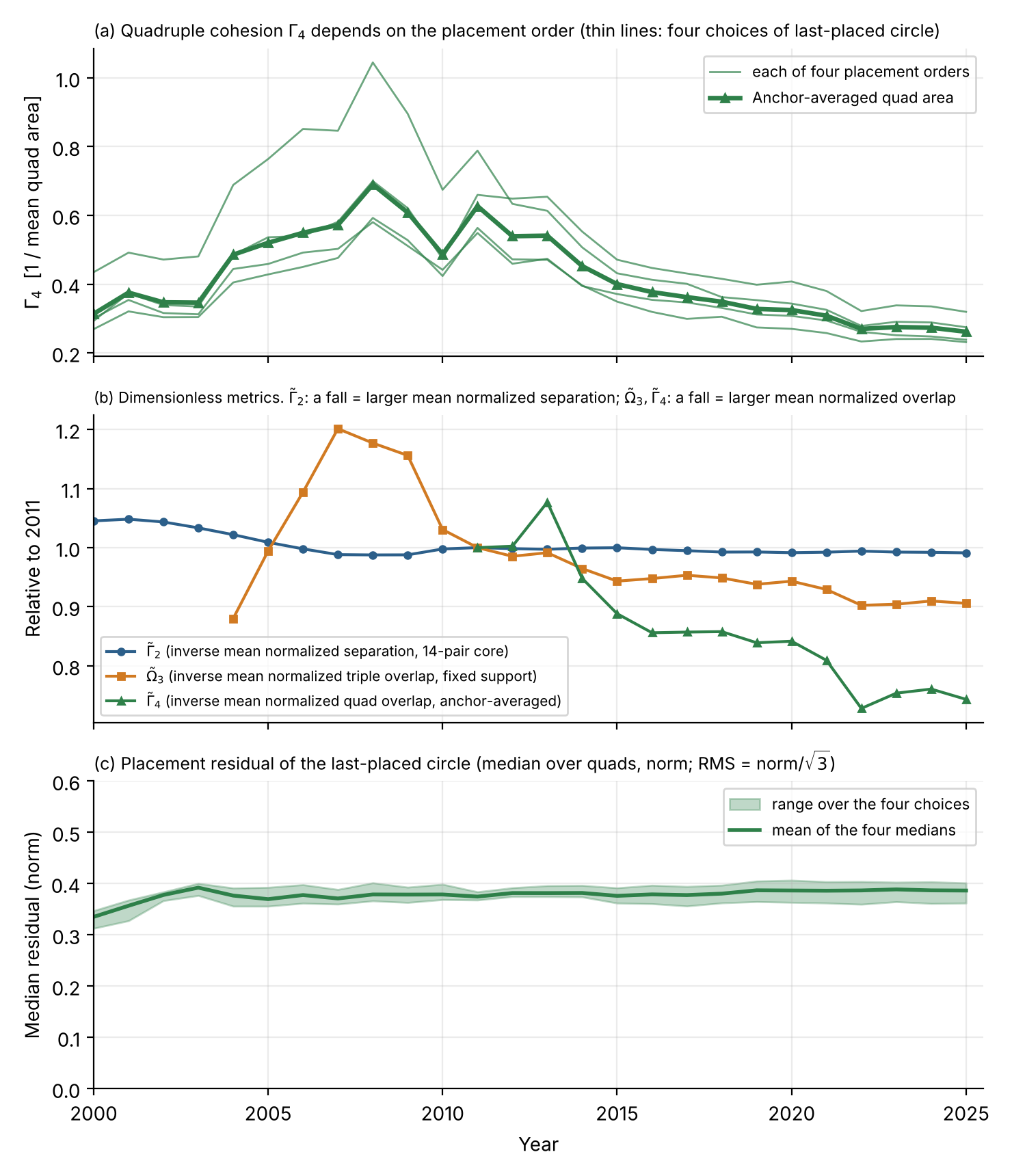}
\caption{Quadruple structure of the PN morphology cluster, on one eligible set of quads with six valid pairs (zero areas retained; grid 500). (a) Quad cohesion $\Gamma_{4}$ for each of the four choices of the last-placed circle (thin lines) and for the quad area averaged over the four choices (thick). (b) The three dimensionless metrics relative to their 2011 values: $\tilde\Gamma_{2}$ (14-pair core), $\tilde\Omega_{3}$ (30 fixed triples) and $\tilde\Gamma_{4}$ (anchor-averaged quad area divided by $\pi r_{\min}^{2}$). For pairwise cohesion, a decline indicates an increase in mean normalized separation; for the triple and quadruple inverse-area metrics, a decline indicates an increase in mean normalized overlap. (c) Median placement residual of the last-placed circle (norm of the three distance residuals divided by the mean distance; RMS equals the norm divided by $\sqrt{3}$): mean of the four choices (line) and range over the four choices (band).}\label{fig:11}
\end{figure}

Four circles are specified by six distances, but a planar configuration of four points has five degrees of freedom, so the placement is over-determined and the quadruple overlap depends on which circle is placed last (Section~\ref{sec:2.6}). We therefore report the quantities for all four choices. Circles 1--3 are placed by exact triangulation and the fourth by least-squares trilateration (Appendix A, Algorithm C).

\emph{Embedding diagnostics.} At 2025, all 70 quads have six valid pairs and all four placements succeed. The median normalized residual of the last-placed circle is 0.39 (interquartile range 0.35--0.43; for each quad the residuals of the four anchor choices are first averaged, and the median and interquartile range are taken over quads), equivalent to an RMS of 0.22 times the mean distance, and is stable across epochs (Figure~\ref{fig:11}c). No quad has a negative Gram eigenvalue beyond the tolerance of Section~\ref{sec:2.6}, so every set of four distances is realizable in three dimensions, and the third and fourth eigenvalues carry a median of 9.6\% of the squared eigenvalue sum; the distances are therefore approximately, not exactly, planar. The residual is an anchored placement error, not the minimum possible global planar error.

\emph{Placement dependence.} The choice of last-placed circle changes both the number of quads with positive overlap (44--54 of 70 at 2025; 68 of 70 for the anchor-averaged area; 32 positive under all four choices) and the level of $\Gamma_{4}$ by a factor of 1.38 at 2025 (the ratio of the largest to the smallest of the four values is 1.35--1.51 over 2011--2025 and up to 1.9 before 2011, when only 25--39 quads are eligible; Figure~\ref{fig:11}a). No predicted quad overlap, for any of the four choices or for the anchor-averaged area, exceeds the smallest of the six observed pairwise counts of its quad (checked at 2011, 2015, 2020 and 2025, 70 quads each), so the reconstruction does not violate that upper bound. For 51\% of the quads, the overlap is positive for some choices and zero for others. The correlation of predicted quad area with observed quad-citation counts at 2025 ranges from $r = 0.58$ to $0.73$ across the four choices (0.83 for the anchor-averaged area), compared with 0.955 for triples. The quad counts of Table~\ref{tab:stats} are the sizes of this eligible set; the number with positive overlap is reported here. We therefore regard $\Gamma_{4}$ as exploratory, and report its qualitative behavior only where all choices agree.

\emph{Time dependence.} All four choices, and the anchor-averaged area, peak in 2008 and decline thereafter, apart from a rise in 2011 when the eligible set grows from 39 to 70 quads (Figure~\ref{fig:11}a); before 2011 only 1--39 quads have six valid pairs, so the early variation largely reflects changing membership. Relative to 2011, the scale-free $\tilde\Gamma_{2}$ is unchanged (0.99 in 2025), $\tilde\Omega_{3}$ falls by 9\% and the anchor-averaged $\tilde\Gamma_{4}$ falls by 26\% (0.70--0.76 across the four choices; Figure~\ref{fig:11}b). Both are inverse mean areas, so these falls mean that the mean normalized overlap \emph{increases}, by 9.9\% for triples and 35\% for quads. This is a possible increase in relative higher-order overlap, subject to placement and support effects, while the pairwise normalized geometry is unchanged. The previously reported ``reset mechanism'' at the publication years of \citet{balick2002} and \citet{demarco2009} was an artifact of an underconstrained placement and is withdrawn.

\begin{figure}[htbp]
\centering
\includegraphics[width=\linewidth]{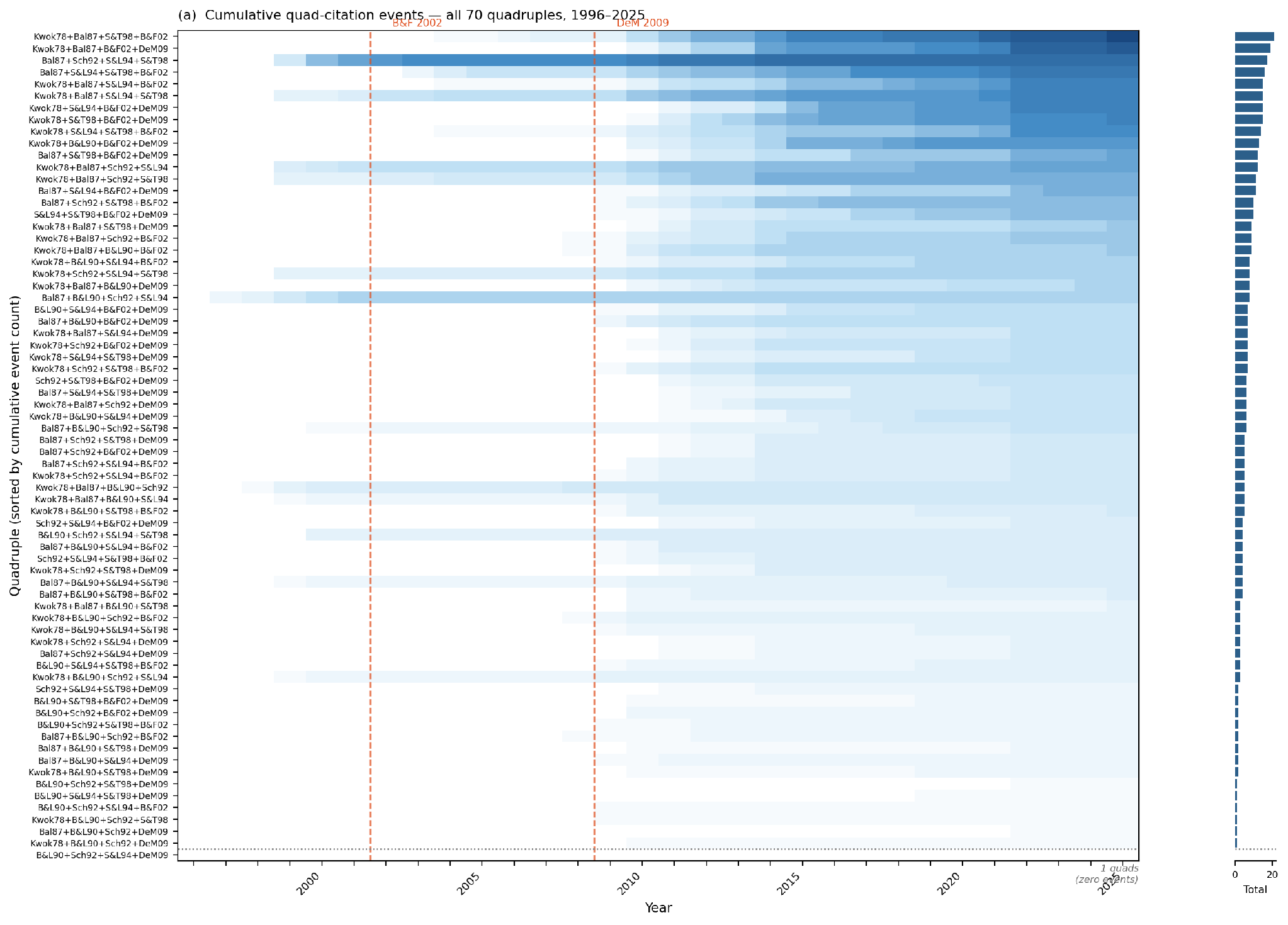}
\caption{Cumulative quad-citation event counts for all $\binom{8}{4}$ = 70 quadruples, 1996--2025, sorted by total count (top = most cited; right margin bar shows total). Of 70 possible quadruples, 69 accumulate at least one event by 2025; the median cumulative count is 5 events per quadruple (121 unique citing papers; 463 total activations across all 70 quadruples). The low counts and late onset for most quadruples, combined with the placement dependence documented in Section~\ref{sec:4.5}, justify the exploratory framing of the quad analysis.}\label{fig:12}
\end{figure}

Figure~\ref{fig:12} shows the cumulative quad-citation event counts for all 70 quadruples. Of 70 possible quadruples, 69 accumulate at least one event by 2025; the median cumulative count is 5 events per quadruple (121 unique citing papers; 463 total activations). The sparsity of the signal and the placement dependence together justify the exploratory framing of the quad analysis.

\section{Discussion}\label{sec:5}

\subsection{The role of review articles in restructuring co-citation geometry}\label{sec:5.1}

The co-citation record of \citet{sahai1998} is consistent with a mechanism by which review articles restructure co-citation clusters, although the evidence here is descriptive; in size-normalized centrality \citet{sahai1998} stays near 1.40 throughout (Figure~\ref{fig:4b}a), so the pattern below is not visible as a change in its relative position. In 2001--2002, \citet{sahai1998} was co-cited primarily with \citet{balick1987} and \citet{kwok1978}. Following the publication of \citet{balick2002}, the citing community rapidly adopted the practice of co-citing all three together: in 2003, 13 of 16 papers citing \citet{sahai1998} also cite at least one other seed paper---the highest co-citation rate in the 2001--2005 window. This does not establish the specific bridge created by the review or a causal mechanism, since a paper citing another seed is common in this densely co-cited cluster, and we have not quantified the pairs and triples involved. A consolidating review creating new co-citation bridges between papers previously cited in separate sub-community contexts is a plausible and testable feature of how reviews function in mature specialties.

\subsection{The raw centrality of \citet{soker1994}}\label{sec:5.2}

The consistent raw geometric centrality advantage of \citet{soker1994} (Section~\ref{sec:4.1}) is largely a size effect: the paper has the second-smallest circle of the eight, raw centrality is strongly negatively rank-correlated with citation count, and the advantage disappears when centrality is normalized by the radii (Figure~\ref{fig:4b}), in which \citet{soker1994} ranks fourth of eight and \citet{balick1987} is the most central throughout most of the window. We therefore do not read the raw lead as evidence of a bridging role. The thematic argument that the jets/accretion disk model connects the ISW shaping sub-theme \citep{kwok1978,balick2002}, the observational sub-theme \citep{sahai1998} and the binarity sub-theme \citep{bond1990,demarco2009} may still be correct, but it rests on the content of the papers and not on this geometry, and we have not tested it with a measure that is both size-normalized and theme-resolved. Small's particle physics cluster (Figure~\ref{fig:3}a) has a clear central paper, Caneschi \& Pignotti (1969); the PN cluster in the normalized geometry has no such distinctive center. This result and the decomposition of Section~\ref{sec:4.3} are two illustrations of one point: in a cumulative count-based geometry, raw distances reflect the sizes of the circles as well as the relations between them, so both an apparent temporal dispersal of the cluster and an apparent central position of a small paper can be largely geometric. Raw distance and centrality measures therefore need a size normalization whenever the represented documents differ substantially in size.

\subsection{Interpreting the decline of cohesion}\label{sec:5.3}

The raw decline of pairwise cohesion, a power law with $\beta \approx 0.3$--$0.4$ (equivalently $\tau_{2} \approx 7$ yr over the fitted window), would naively suggest that the PN morphology papers have drifted apart as the specialty matured. Section~\ref{sec:4.3} shows that this reading is not supported: mean radius growth accounts for about 92\% of the endpoint logarithmic decline (a descriptive decomposition, not a causal fraction), and the scale-free cohesion of the core pairs changes by only $-5$\% (95\% CI $-10$ to $-1$\%). What the analysis supports is narrower. Over 2000--2025 the dominant change in the cumulative geometry of the six core papers is scale growth, and the raw measures decay mainly because the cited papers keep accumulating citations. The aggregate normalized change is small but not zero, individual pairs move in both directions (nine of fourteen normalized separations increase, five decrease), and the mean cosine and Jaccard similarities each fall by 15--16\%. A cumulative curve cannot rule out changes in recent annual citing behavior, and a rolling-window similarity (not computed here) would be needed to test it. We therefore find no evidence that the pairwise structure has changed by anything like the raw decline, but we do not claim stationarity. The exponential floor $c_{\infty} \approx 0.070$ is a property of the fitted form over this window and is not evidence of a persisting core. Future work could apply the method to other specialties (dark energy, gravitational waves, exoplanets) with equal-length windows, to test whether the normalized cohesion and the growth exponent differ among specialties.

\subsection{Co-citation geometry and document embeddings}\label{sec:5.4}

The subject space of \citet{small1974} anticipates, in spirit, what is now called an embedding in machine learning and natural language processing. In both frameworks, documents are mapped to positions in a geometric space where proximity encodes intellectual or semantic similarity, derived from statistical patterns of co-occurrence in a large corpus. The temporal extension developed in this work---recomputing the geometric configuration at each annual epoch---has a conceptual parallel in dynamic word embeddings \citep{kim2014,hamilton2016}. We suggest that co-citation geometry and modern embedding methods could potentially be combined, using embedding-derived distances as a complement or alternative to circle-model distances for documents with sparse citation histories.

\subsection{Higher-order structure and the limits of the circle model}\label{sec:5.5}

The tri-citation reconstruction is the strongest result. At the 2025 epoch, triple-overlap areas computed from single and pairwise citation counts reconstruct observed tri-citation counts more accurately than the local lower-order baselines (Table~\ref{tab:tribase}); in particular the error is substantially smaller than that of a local maximum-entropy model fitted to the three pairwise margins. A global eight-seed maximum-entropy model, fitted to all 28 pairwise counts, does somewhat better (RMSE 3.5 against 4.2; the correlations are 0.957 and 0.955 and the errors of the two models are correlated at 0.97), so the circle model is competitive with, not better than, the best lower-order baseline we tried. This indicates that the geometric assumptions, notably uniform discs, provide an effective reconstruction rule for this corpus. It does not establish that higher-order counts are identifiable from pairwise information alone, nor that the advantage generalizes to other specialties, and a deterministic function of the margins cannot add information to them. Two caveats apply. The test uses one cluster, with the same ordering of the models at every cumulative epoch from 2011 to 2025 (Table~\ref{tab:epochs}), and the observed counts are cumulative, so the 56 triples and the successive epochs are not independent observations. And the Fr\'echet bounds are wide (mean width 42 citations), so a correlation of $0.955$ is partly a statement that triples with large pairwise counts also have large triple counts; the baselines show that the model does better than that. A second specialty would be a stronger test; the epochs add robustness within this series, not independence.

At quad order the model reaches its limit. The six distances are over-determined in the plane (median RMS residual 0.22 of the mean distance), the quad overlap depends on the order of placement, and the correlation with observed counts is lower and varies from 0.58 to 0.83 depending on the convention (Section~\ref{sec:4.5}). The timescale $\tau_{3}$ is far more uncertain than $\tau_{2}$ (4 to \textgreater{} 50 yr across the threshold grid) and the two should not be compared as rates, since $\Gamma_{2}$ and $\Omega_{3}$ have different units and supports; on a fixed support, raw $\Omega_{3}$ declines with an exponent about 2.7 times that of $\Gamma_{2}$ on the same window, qualitatively compatible with area scaling but not a clean quantitative test (Section~S1.3), while the scale-free $\tilde\Omega_{3}$ is non-monotonic. Triple- and quad-order structure is useful for reconstruction but cannot yet support dynamical conclusions.

\subsection{Scale growth and a growth-based scaling argument}\label{sec:5.6}

A short argument, developed in the Supplementary Material (Section~S1), connects the raw exponent to the growth of the cited papers. If the cumulative counts of the core papers grow as $c_{i}(t) \propto (t-t_{0})^{\alpha_{i}}$ (we call $\alpha$ a growth exponent), the radii grow as $t^{\alpha/2}$; at fixed relative geometry, distances scale with the radii, so $\Gamma_{2}$ declines as $t^{-\alpha/2}$, and areas scale with the counts, so $\Omega_{3}$ and $\Gamma_{4}$ decline as $t^{-\alpha}$. This is exact only under a common dilation; with heterogeneous exponents the reference exponent is a radius- and pair-weighted mean of the $\alpha_{i}/2$. For the six core papers the mean growth exponent since 1996 is $\bar\alpha \approx 0.73$, an approximate $\beta \approx 0.37$. The more direct test is the scale-only reference, computed on the same core, window, origin and loss: its exponent is 0.37 at the origin 1995 (raw 0.40) and 0.31 with a free origin (raw 0.31). The mean radius sum itself grows as $t^{0.35}$. This supports the hypothesis that the pairwise exponent is set by the growth of the cited papers; it does not explain why $\alpha < 1$ (citation aging and sub-linear attachment both produce it, and we have not tested between them), and the relation $\beta = \alpha/2$ is checked on one cluster, with a free-origin exponent that depends on the assumed origin. Whether the exponent differs between specialties is the natural test in the multi-specialty comparison. We do not draw an analogy to critical phenomena: $\beta$ is a fitted exponent of a time series and not of an order parameter measured against a control parameter.

\subsection{Limitations}\label{sec:5.7}

(i) One specialty and eight purposively chosen seeds; the leave-one-out results address sensitivity to the composition of the set but not to its selection. (ii) The citing records include non-refereed items (Section~\ref{sec:3.1}); the filter is deliberately not stricter. (iii) The bootstrap resamples citing papers given the seeds; it does not capture seed selection, the model's uniform-density assumption (documents with heterogeneous citing sub-communities are averaged out), or the ADS coverage of the citing literature. (iv) Fits of power-law and exponential forms over 26 epochs of a monotone, cumulative series are easy to fit well; high $R^{2}$ values do not discriminate between them, and the origin and window affect the exponent. (v) Quad and, to a lesser extent, triple results depend on the geometric placement.

\section{Conclusions}\label{sec:conc}

We extended Small's circle model, which used triple overlaps for a single snapshot, to annual epochs, and tested its higher-order predictions at triple and quadruple order for the planetary nebulae morphology literature. The main findings are: (1) triple-overlap areas of the circle model reconstruct observed tri-citation counts from single and pairwise counts (Pearson $r = 0.955$) more accurately than a local maximum-entropy model fitted to the pairwise margins and almost as accurately as a global eight-seed model that uses all 28 pairwise counts (RMSE 4.2 against 3.5), which shows that the uniform-disc assumption is an effective reconstruction rule for this corpus; (2) the raw pairwise cohesion of a fixed 14-pair core declines as a power law with exponent 0.31--0.40, and mean radius growth accounts for about 92\% of its endpoint logarithmic decline, while the scale-free cohesion changes by only $-5$\% (this does not rule out changes in individual pairs or in recent citing behavior, and conventional cosine and Jaccard similarities decline by 15--16\% over the same interval, so the apparent stability of relative co-citation structure depends on the normalization adopted); the same size effect explains the raw centrality lead of \citet{soker1994} (first of eight raw, fourth of eight size-normalized), a warning for the interpretation of circle-model maps; (3) exponential timescales are window-dependent descriptors, and the apparent difference between $\tau_{2}$ and $\tau_{3}$ is not evidence of different dynamics; and (4) quadruple placement is over-determined and order-dependent, so quad results are exploratory, and the relative higher-order overlap may have increased since 2011, subject to placement and support effects. The code and data are archived for reuse, and the method applies directly to other specialties.

\section*{Acknowledgments}

The author dedicates this paper to Dr. Michael J. Kurtz in gratitude to many years of inspiration and mentorship. This research has made use of the Astrophysics Data System, funded by NASA under Cooperative Agreement 80NSSC21M0056.

\section*{CRediT authorship contribution statement}

Edwin A. Henneken: Writing -- original draft, Visualization, Methodology, Investigation, Conceptualization, Formal analysis, Data curation.

\section*{Competing interests}

The author is employed by the Smithsonian Astrophysical Observatory and works on the NASA Astrophysics Data System (ADS/SciX), the source of the citation data analyzed in this paper. The author has no other competing interests to declare.

\section*{Funding}

This research received no specific external funding. The NASA Astrophysics Data System is funded by NASA under Cooperative Agreement 80NSSC21M0056 (see Acknowledgments).

\section*{Data availability}

The derived annual time series used to produce all figures and tables in this paper---cumulative citation counts $C_{i}(t)$, cumulative co-citation counts $C_{ij}(t)$, cumulative tri-citation counts $C_{ijk}(t)$, and cumulative quad-citation counts $C_{ijkl}(t)$ for the eight PN morphology seed papers (1996--2025)---are deposited at Zenodo (\citealp{henneken2026data}; \url{https://doi.org/10.5281/zenodo.24950574}), together with the filtered citation edge list for the seed papers (3,155 edges, 1996--2025), the numerical data behind each figure and table, and the fit results and sensitivity tables, including the outputs of the code release v2.0.3 (bootstrap, centrality, global maximum-entropy, quad and numerical-check results). These data are sufficient to reproduce all results and figures without access to the raw ADS bulk citation files. The raw ADS citation edges cannot be redistributed directly under ADS terms of service, but are accessible to registered users via the ADS bulk data export at https://ui.adsabs.harvard.edu/help/api/. The analysis code (Python, including the circle-model geometry engine, temporal pipeline, and all figure-generation scripts) is archived at Zenodo (\citealp{henneken2026code}; \url{https://doi.org/10.5281/zenodo.24948905}) and developed openly on GitHub (\url{https://github.com/ehenneken/pn-cocitation-software}). The ADS snapshot used in this analysis was retrieved in June 2026 (snapshot identifier: ads\_citations\_2026-06).

\section*{Declaration of generative AI and AI-assisted technologies in the writing process}

During the preparation of this work, the author used Claude Sonnet 5.5 and Claude Code to optimize the software used to generate the data and to generate the pseudo code shown in Appendix A. In addition, the author used Claude Sonnet 5.5 to help improve grammar and overall readability of the paper. The author reviewed the data as needed and takes full responsibility for the accuracy of the data.

\bibliographystyle{apalike-doi}
\bibliography{references}

\appendix
\section{Pipeline pseudo-code}\label{sec:A}

This appendix provides step-by-step pseudo-code for the three core stages of the analysis pipeline. Notation follows Table~\ref{tab:notation} (Section~\ref{sec:2.2}) throughout. The Python implementation is available at the repository listed in the Data Availability section.

\emph{Conventions: uppercase identifiers denote sets or matrices; lowercase identifiers denote scalars or per-element quantities. Lines beginning with $\triangleright$ are comments. Indentation denotes block structure.}

\subsection{Data filtering and cumulative count construction}\label{sec:A.1}

This stage reads the ADS bulk citation file and produces annual cumulative citation, co-citation, tri-citation, and quad-citation counts. Corresponds to Sections~\ref{sec:3.1} and \ref{sec:3.3}.

\begin{lstlisting}[caption={Data Filtering and Cumulative Count Construction (Sections~\ref{sec:3.1}, \ref{sec:3.3})}, label={alg:A}]
$\triangleright$ Inputs
ADS_FILE   $\leftarrow$ path to bulk citation file (one row per citation edge, format: cited_bibcode TAB citing_bibcode)
S          $\leftarrow$ seed set of n = 8 bibcodes (Table (*@\ref{tab:seed}@*), Section (*@\ref{sec:3.2}@*))
Y$_{0}$, Y$_{1}$     $\leftarrow$ analysis window endpoints (1996, 2025)

$\triangleright$ Outputs
C[i][t]        $\leftarrow$ cumulative citation count for seed i at epoch t
C$_{ij}$[i,j][t]    $\leftarrow$ cumulative co-citation count for pair (i,j) at epoch t
C$_{ijk}$[i,j,k][t] $\leftarrow$ cumulative tri-citation count for triple (i,j,k) at epoch t
C$_{ijkl}$[i,j,k,l][t] $\leftarrow$ cumulative quad-citation count for quadruple (i,j,k,l) at epoch t

$\triangleright$ Step 1: Streaming filter
initialize all annual counts $\leftarrow$ 0
for each row (cited, citing) in ADS_FILE:
  y $\leftarrow$ integer(citing[0:4])                    $\triangleright$ year from bibcode characters 0-3
  if cited $\notin$ S  or  y $\notin$ [Y$_{0}$, Y$_{1}$]: continue
  record[y][citing].add(cited)                 $\triangleright$ accumulate seeds cited by this paper

$\triangleright$ Step 2: Aggregate annual counts (binary per citing paper; single pass over R)
for each year y, citing paper p, and seed set R = record[y][p]:
  for each i $\in$ R:
    annual_cit[i][y] += 1
  for each pair (i, j) $\subseteq$ R  with i < j:
    annual_cocit[i,j][y] += 1
  for each triple (i, j, k) $\subseteq$ R  with i < j < k:
    annual_tricit[i,j,k][y] += 1
  for each quadruple (i, j, k, l) $\subseteq$ R  with i < j < k < l:
    annual_quadcit[i,j,k,l][y] += 1

$\triangleright$ Step 3: Convert to cumulative counts
for each i $\in$ S and all n-tuple keys:
  initialize cumulative[key][Y$_{0}$] $\leftarrow$ annual[key][Y$_{0}$]
  for t = Y$_{0}$+1 to Y$_{1}$:
    cumulative[key][t] $\leftarrow$ cumulative[key][t$-$1] + annual[key][t]

$\triangleright$ Step 4: Serialize to JSONL (one record per year)
for each t $\in$ [Y$_{0}$, Y$_{1}$]:
  write { year: t, citation_counts: {...}, cocitation_counts: {...},
  tricitation_counts: {...}, quadcitation_counts: {...} }
\end{lstlisting}

\subsection{Pairwise distance computation and scalar cohesion metrics}\label{sec:A.2}

This stage constructs the annual distance matrix $D(t)$ from the cumulative counts and derives $\Gamma_{2}(t)$ and $\kappa_{i}(t)$. Corresponds to Sections~\ref{sec:2.3}, \ref{sec:2.5}, and \ref{sec:2.7}.

\begin{lstlisting}[caption={Pairwise Distance Computation and Cohesion Metrics (Sections~\ref{sec:2.3}, \ref{sec:2.5}, \ref{sec:2.7})}, label={alg:B}]
$\triangleright$ Inputs
C[i][t], C$_{ij}$[i,j][t]  $\leftarrow$ from Algorithm A
c$^{\mathrm{min}}$                  $\leftarrow$ minimum co-citation threshold (baseline: 5)

$\triangleright$ Outputs
D[i,j][t]   $\leftarrow$ pairwise distance matrix (NaN if pair invalid)
$\Gamma_{2}$[t]       $\leftarrow$ pairwise cluster cohesion
$\kappa_{i}$[t]       $\leftarrow$ geometric centrality per paper

$\triangleright$ Subroutine: lens_area(r$_{1}$, r$_{2}$, d)
function lens_area(r$_{1}$, r$_{2}$, d):
  if d $\geq$ r$_{1}$ + r$_{2}$: return 0
  if d $\leq$ |r$_{1}$ $-$ r$_{2}$|: return $\pi$ $\cdot$ min(r$_{1}$, r$_{2}$)$^{2}$
  $\alpha_{1}$ $\leftarrow$ 2 $\cdot$ arccos( (d$^{2}$ + r$_{1}^{2}$ $-$ r$_{2}^{2}$) / (2 d r$_{1}$) )
  $\alpha_{2}$ $\leftarrow$ 2 $\cdot$ arccos( (d$^{2}$ + r$_{2}^{2}$ $-$ r$_{1}^{2}$) / (2 d r$_{2}$) )
  return $\tfrac{1}{2}$ $\cdot$ ( r$_{1}^{2}$($\alpha_{1}$ $-$ sin $\alpha_{1}$) + r$_{2}^{2}$($\alpha_{2}$ $-$ sin $\alpha_{2}$) )

$\triangleright$ Subroutine: solve_distance(c$_{i}$, c$_{j}$, c$_{ij}$)
function solve_distance(c$_{i}$, c$_{j}$, c$_{ij}$):
  if c$_{ij}$ < c$^{\mathrm{min}}$: return NaN
  r$_{i}$ $\leftarrow$ $\surd$(c$_{i}$/$\pi$);  r$_{j}$ $\leftarrow$ $\surd$(c$_{j}$/$\pi$)
  if c$_{ij}$ $\geq$ $\pi$ $\cdot$ min(r$_{i}$,r$_{j}$)$^{2}$ $-$ $\delta$: return |r$_{i}$ $-$ r$_{j}$|          $\triangleright$ boundary case: full containment
  lo $\leftarrow$ |r$_{i}$ $-$ r$_{j}$| + $\varepsilon$;  hi $\leftarrow$ r$_{i}$ + r$_{j}$ $-$ $\varepsilon$                   $\triangleright$ root strictly interior
  return Brent( f(d) = lens_area(r$_{i}$,r$_{j}$,d) $-$ c$_{ij}$, lo, hi, tol=10$^{-6}$ )

$\triangleright$ Main loop
for each epoch t $\in$ [Y$_{0}$, Y$_{1}$]:
  for each pair (i, j) with i < j:
    D[i,j][t] $\leftarrow$ solve_distance( C[i][t], C[j][t], C$_{ij}$[i,j][t] )
  for each i $\in$ S:
    valid_dists $\leftarrow$ { D[i,j][t] : j $\neq$ i, D[i,j][t] $\neq$ NaN }
    $\kappa_{i}$[t] $\leftarrow$ 1 / mean(valid_dists)  if |valid_dists| $\geq$ 3  else NaN
  all_valid $\leftarrow$ { D[i,j][t] : all pairs, D[i,j][t] $\neq$ NaN }
  $\Gamma_{2}$[t] $\leftarrow$ 1 / mean(all_valid)  if |all_valid| $\geq$ 2  else NaN
\end{lstlisting}

\subsection{Higher-order overlap computation and exponential decay fitting}\label{sec:A.3}

This stage computes triple and quadruple overlap areas and fits exponential decay models to extract $\tau_{2}$ and $\tau_{3}$. Corresponds to Sections~\ref{sec:2.6}, \ref{sec:2.8}, and \ref{sec:2.9}.

\begin{lstlisting}[caption={Higher-Order Overlap and Exponential Fitting (Sections~\ref{sec:2.6}, \ref{sec:2.8}, \ref{sec:2.9})}, label={alg:C}]
$\triangleright$ Inputs
D[i,j][t], C[i][t]  $\leftarrow$ from Algorithm B
T$^{\mathrm{min}}$               $\leftarrow$ minimum triple area threshold (baseline: 0.1)
n$^{\mathrm{grid}}$              $\leftarrow$ grid resolution (baseline: 500; figures: up to 2500)

$\triangleright$ Outputs
$\Omega_{3}$[t], $\Gamma_{4}$[t]   $\leftarrow$ triple attenuation and quadruple cohesion
$\tau_{2}$, $\tau_{3}$         $\leftarrow$ fitted timescales

$\triangleright$ Subroutine: place_circles(D_local, n)
$\triangleright$   Circles 1-3: exact triangulation. Circle k$\geq$4: least-squares trilateration.
function place_circles(D_local, n):   $\triangleright$ returns center coordinates only
  x[1] $\leftarrow$ 0;  y[1] $\leftarrow$ 0;  x[2] $\leftarrow$ D_local[1,2];  y[2] $\leftarrow$ 0
  $\triangleright$ Circle 3: triangulate from circles 1 and 2
  cos_$\alpha$ $\leftarrow$ (D_local[1,3]$^{2}$ + D_local[1,2]$^{2}$ $-$ D_local[2,3]$^{2}$) / (2$\cdot$D_local[1,3]$\cdot$D_local[1,2])
  if $|$cos_$\alpha|$ $>$ 1 + 10$^{-9}$: return none   $\triangleright$ triangle inequality violated
  x[3] $\leftarrow$ D_local[1,3] $\cdot$ clamp(cos_$\alpha$, $-$1, 1);  y[3] $\leftarrow$ $\surd$(D_local[1,3]$^{2}$ $-$ x[3]$^{2}$)
  $\triangleright$ Circle k$\geq$4: least-squares to all k$-$1 already-placed circles
  for k = 4 to n:
    f(px,py) $\leftarrow$ $\Sigma_{j=1}$^(k$-$1) ( $\surd$((px$-$x[j])$^{2}$+(py$-$y[j])$^{2}$) $-$ D_local[j,k] )$^{2}$
    (x[k], y[k]) $\leftarrow$ argmin f  using Nelder-Mead with tol=10$^{-8}$, started from both sides of the line through
                              the first two centers (+y and $-$y); keep the solution with the smaller f
    norm_resid[k] $\leftarrow$ $\surd$(f(x[k],y[k])) / mean(D_local[j,k] for j < k)
  return { (x[k], y[k]) : k=1$\ldots$n },  max(norm_resid)   $\triangleright$ radii passed separately to grid_overlap

$\triangleright$ Subroutine: grid_overlap(centers, radii, n$^{\mathrm{grid}}$)
function grid_overlap(centers, radii, n$^{\mathrm{grid}}$):
  [xlo,xhi,ylo,yhi] $\leftarrow$ bounding box of circles + max(r$_{k}$) padding
  dx $\leftarrow$ (xhi$-$xlo)/(n$^{\mathrm{grid}}-$1);  dy $\leftarrow$ (yhi$-$ylo)/(n$^{\mathrm{grid}}-$1)
  count $\leftarrow$ number of grid points (gx,gy) inside all circles
  return count $\cdot$ dx $\cdot$ dy

$\triangleright$ Triple attenuation $\Omega_{3}$(t)
for each epoch t:
  T_areas $\leftarrow$ []
  for each triple (i,j,k) $\subseteq$ S:
    if any pairwise distance NaN or triangle invalid: continue
    centers $\leftarrow$ place_circles( {d$_{ij}$,d$_{ik}$,d$_{jk}$}, 3 )
    T$_{ijk}$ $\leftarrow$ grid_overlap(centers, {r$_{i}$,r$_{j}$,r$_{k}$}, n$^{\mathrm{grid}}$)
    if T$_{ijk}$ $\geq$ T$^{\mathrm{min}}$: T_areas.append(T$_{ijk}$)
  $\Omega_{3}$[t] $\leftarrow$ 1 / mean(T_areas)  if |T_areas| $\geq$ 3  else NaN

$\triangleright$ Quadruple cohesion $\Gamma_{4}$(t)  [exploratory; one convention for all quad quantities]
for each epoch t:
  eligible $\leftarrow$ [];  Q_all $\leftarrow$ [];  resid_all $\leftarrow$ []
  for each quadruple q = (i,j,k,l) of S (seeds in sorted order):
    if any of the six pairwise distances is missing: continue
    for each choice a of the last-placed circle (4 choices):
      centers, norm_res $\leftarrow$ place_circles( {six distances, anchor a last}, 4 )
      if placement fails (triangle inequality violated for the first three circles): break
      Q[a] $\leftarrow$ grid_overlap(centers, radii, n$^{\mathrm{grid}}$);  resid[a] $\leftarrow$ norm_res   $\triangleright$ zeros are retained
    if all four placements succeeded:
      eligible.append(q);  Q_all.append(Q[1..4]);  resid_all.append(resid[1..4])
      record the Gram-matrix diagnostics of the four-point distance matrix
  for each choice a:  $\Gamma_{4}^{(a)}$[t] $\leftarrow$ 1 / mean(Q_all[:,a])
  $\Gamma_{4}$[t] (anchor-averaged) $\leftarrow$ 1 / mean( mean over a of Q_all[:,a] )
  $\tilde\Gamma_{4}$[t] $\leftarrow$ the same with Q divided by $\pi r_{\min}^{2}$ of the quad
  report |eligible|, the numbers with Q $>$ 0 under each choice, under all four and under at least one,
         the median and interquartile range of the anchor-averaged residual, and the Gram-matrix diagnostics
  $\triangleright$ No minimum number of eligible quads is imposed; |eligible| is reported for every epoch (1--70). The supported
  $\triangleright$ comparison is limited to epochs from 2011, when all 70 quads are eligible, because membership changes before.

$\triangleright$ Exponential decay fitting
function fit_decay(years, values):
  $\triangleright$ Model: $\Gamma$(t) = a $\cdot$ exp($-$(t $-$ t$_{0}$)/$\tau$) + c$\infty$
  fit (a, $\tau$, c$\infty$) by bounded nonlinear least squares (scipy curve_fit with parameter bounds, i.e. trust-region reflective, not Levenberg-Marquardt)
  return $\tau$, c$\infty$, R$^{2}$

$\tau_{2}$, c$\infty_{2}$, R$^{2}_{2}$ $\leftarrow$ fit_decay(YEARS, $\Gamma_{2}$)
$\tau_{3}$, c$\infty_{3}$, R$^{2}_{3}$ $\leftarrow$ fit_decay(YEARS, $\Omega_{3}$)

$\triangleright$ Fixed core set and cohesion fits (Section~(*@\ref{sec:2.8}@*)); all fits by nonlinear least squares on the linear scale
n_valid[t] $\leftarrow$ number of valid pairs at epoch t
s $\leftarrow$ first epoch with n_valid[t] $\geq \lfloor \max_t$ n_valid[t] / 2 $\rfloor$          $\triangleright$ half-coverage start
CORE $\leftarrow$ { (i,j) : pair valid at s }                  $\triangleright$ stays valid for t $\geq$ s (cumulative counts do not decrease)
for t $\geq$ s:  $\Gamma_{2}$[t] $\leftarrow$ 1 / mean( d$_{ij}$[t] for (i,j) in CORE )
                $\tilde\Gamma_{2}$[t] $\leftarrow$ 1 / mean( d$_{ij}$[t] / (r$_{i}$[t] + r$_{j}$[t]) for (i,j) in CORE )
$\tau_{2}$, c$_\infty$ $\leftarrow$ fit a $\cdot$ exp($-$(t$-$s)/$\tau$) + c$_\infty$  with 0.5 $\leq \tau \leq$ 200
$\beta_{free}$, t$_{0}$ $\leftarrow$ fit A $\cdot$ (t $-$ t$_{0}$)$^{-\beta}$,  1900 $\leq$ t$_{0} \leq$ s $-$ 0.5,  0.05 $\leq \beta \leq$ 5  (best of 3 starts)
$\beta_{1995}$ $\leftarrow$ fit A $\cdot$ (t $-$ 1995)$^{-\beta}$

$\triangleright$ Citing-document bootstrap (Section~(*@\ref{sec:2.9}@*))
for b = 1 to n$_{boot}$ (1000):
  for each year y: resample the citing papers of year y with replacement, keeping each paper's seed vector
  recompute annual and cumulative counts, distances                    $\triangleright$ Algorithm A, B
  s, CORE $\leftarrow$ half-coverage rule on the resampled counts (or: keep the original s and CORE)
  if any pair in CORE is invalid at some t $\geq$ s: count as unusable; continue
  record $\tau_{2}$, $\beta_{1995}$, $\beta_{free}$, $\tilde\beta$ (fit of $\tilde\Gamma_{2}$), share of the decline due to radius growth
CI$_{95}$ $\leftarrow$ 2.5th and 97.5th percentiles over usable resamples; report the number of unusable resamples
$\triangleright$ Three variants differ in what is held fixed: (1) adaptive core and start year recomputed on each resample (headline);
$\triangleright$ (2) original s and CORE kept, resamples with any invalid core pair rejected (702 of 1000 usable);
$\triangleright$ (3) conditional on the observed initial state: the citing papers of 1996--2000 are held fixed and only later years are
$\triangleright$     resampled, so s and CORE are unchanged (all 1000 usable)

$\triangleright$ Approximate residual-resampling bootstrap for $\tau_{3}$
residuals $\leftarrow$ $\Omega_{3}$[t] $-$ fit_decay_curve(t, $\tau_{3}$, c$\infty_{3}$)  for valid t
for b = 1 to 2000:
  $\Omega_{3}$_b[t] $\leftarrow$ fit_decay_curve(t, $\tau_{3}$, c$\infty_{3}$) + resample(residuals)
  $\tau_{3}$_b[b], _, _ $\leftarrow$ fit_decay(YEARS, $\Omega_{3}$_b)
CI$_{95}$($\tau_{3}$) $\leftarrow$ [percentile($\tau_{3}$_b, 2.5), percentile($\tau_{3}$_b, 97.5)]
\end{lstlisting}

\emph{All subroutines are implemented in Python; the Brent solver uses scipy.optimize.brentq, the least-squares minimization uses scipy.optimize.minimize (Nelder-Mead), nonlinear least squares uses scipy.optimize.curve\_fit, and grid integration uses NumPy broadcasting. The bootstrap uses a fixed random seed (42). The tri-citation baselines are the Fr\'echet bounds (lower $\max\{0, c_{ij}+c_{ik}-c_{i}, c_{ij}+c_{jk}-c_{j}, c_{ik}+c_{jk}-c_{k}\}$, upper $\min\{c_{ij}, c_{ik}, c_{jk}\}$), a local maximum-entropy table fitted by iterative proportional fitting (tolerance $10^{-10}$ in counts), the Kirkwood product $N c_{ij}c_{ik}c_{jk}/(c_{i}c_{j}c_{k})$ and independence $c_{i}c_{j}c_{k}/N^{2}$; the scale-only reference is $1/\langle u_{p}(s)\,(r_{i}(t)+r_{j}(t))\rangle$ with $u_{p}(s)=d_{ij}(s)/(r_{i}(s)+r_{j}(s))$; the global maximum-entropy comparator (\texttt{maxent\_global.py}) is an iterative proportional fit of the $2^{8}$ table with the all-zero cell fixed at zero to all single and pairwise counts; the size-normalized centrality is in \texttt{centrality.py} and the bootstrap conditional on the 1996--2000 history in \texttt{bootstrap\_conditional.py}; the quad diagnostics (all four anchors, Gram eigenvalues, eligible set, zeros retained) are implemented in quads.py. The numerical checks of Appendix~\ref{sec:B} and Section~\ref{sec:4.5} (grid integration against the closed-form area, optimizer convergence, placement ratios, and the quad upper-bound check) are in \texttt{checks.py}. Maximum observed pair counts are used consistently (28 pairs, 56 triples, 70 quads are the theoretical maxima). See the repository listed in the Data Availability section for complete source code and unit tests.}

\section{Geometry of the circle model}\label{sec:B}

This appendix gives analytic versions of the geometric arguments that \citet{small1974} presents in his two appendices, in the notation of Section~\ref{sec:2.2}. The closed-form expressions were checked numerically against the pipeline, as described below.

\subsection{Distance from overlap}\label{sec:B.1}

Two discs of radii $r_{1}, r_{2}$ with centres a distance $d$ apart, $|r_{1}-r_{2}| < d < r_{1}+r_{2}$, overlap in a lens of area
\begin{equation}
  A(d) = r_{1}^{2}\left(\alpha_{1} - \tfrac12\sin 2\alpha_{1}\right) + r_{2}^{2}\left(\alpha_{2} - \tfrac12\sin 2\alpha_{2}\right),
  \quad \cos\alpha_{1} = \frac{d^{2}+r_{1}^{2}-r_{2}^{2}}{2dr_{1}},\ \cos\alpha_{2} = \frac{d^{2}+r_{2}^{2}-r_{1}^{2}}{2dr_{2}},
  \label{eq:lens}
\end{equation}
\noindent where $\alpha_{1}, \alpha_{2}$ are the half-angles subtended by the common chord at the two centres. Differentiating, $\mathrm{d}A/\mathrm{d}d = -2h$, where $h = r_{1}\sin\alpha_{1} = r_{2}\sin\alpha_{2}$ is the half-length of the chord, which is positive in the open interval. $A$ therefore decreases strictly from $\pi\min(r_{1},r_{2})^{2}$ at full containment ($d = |r_{1}-r_{2}|$) to $0$ at tangency ($d = r_{1}+r_{2}$), so for any observed co-citation count $0 < c_{ij} < \min(c_{i},c_{j})$, setting $A = c_{ij}$ with $r_{i}=\sqrt{c_{i}/\pi}$ has exactly one solution for $d$, and a bracketing root finder (Brent's method) always finds it. Because $c_{ij} \leq \min(c_{i},c_{j})$, the boundary case $c_{ij} = \min(c_{i},c_{j})$ is full containment, for which we set $d = |r_{i}-r_{j}|$; it does not occur among the 660 pair-epochs with $c_{ij} \geq c^{min}$ in the PN data. Pairs with $c_{ij} < c^{min}$ are not assigned a distance (Section~\ref{sec:2.2}).

\subsection{Scale invariance}\label{sec:B.2}

\emph{Lemma.} The area of any intersection of discs is homogeneous of degree two: if all radii and distances are multiplied by $s$, the area is multiplied by $s^{2}$. (Scaling the plane by $s$ scales areas by $s^{2}$.) \emph{Consequences.} Suppose every count is multiplied by $\lambda$. Radii scale by $\sqrt{\lambda}$ and overlap areas, which equal counts, by $\lambda$; by the lemma the distances solving Equation~\ref{eq:lens} scale by $\sqrt{\lambda}$, so the normalized separation $d_{ij}/(r_{i}+r_{j})$ is unchanged. Hence, on a fixed support (the same set of valid pairs, triples and quads before and after rescaling; an absolute threshold such as $c^{min}$ is not itself scale invariant), $\Gamma_{2} = 1/\langle d_{ij}\rangle$ scales as $\lambda^{-1/2}$, while the triple and quad intersection areas scale as $\lambda$. Their inverse mean areas, $\Omega_{3}$ and $\Gamma_{4}$, therefore scale as $\lambda^{-1}$. The normalized quantities $\tilde\Gamma_{2}$, $\tilde\Omega_{3}$ and $\tilde\Gamma_{4}$ are invariant under this common rescaling, provided the placement convention is scale equivariant (as the least-squares placement is). If counts grow as $c_{i} \propto t^{\alpha}$ with a common exponent, $\Gamma_{2} \propto t^{-\alpha/2}$ and $\Omega_{3} \propto t^{-\alpha}$ at fixed relative geometry. This is the content of Section~\ref{sec:4.3} and Section~S1; the code tests it directly (counts multiplied by 4 give distances multiplied by 2).

\subsection{Triple and quad overlap}\label{sec:B.3}

The intersection of $n$ discs is bounded by arcs of the individual circles. For circle $i$ with centre $(x_{i},y_{i})$ and radius $r_{i}$, collect the polar angles of its intersection points with all other circles; these split it into arcs, and an arc is a boundary arc of the common region if its midpoint lies inside all other discs. By Green's theorem, an arc from angle $a$ to $b$ (counter-clockwise) contributes
\begin{equation}
  \tfrac12\left[r_{i}^{2}(b-a) + x_{i}r_{i}(\sin b - \sin a) - y_{i}r_{i}(\cos b - \cos a)\right]
  \label{eq:arc}
\end{equation}
\noindent to the area, and the area of the common region is the sum over boundary arcs; if there are none, the region is empty. This covers the usual configurations (three arcs for the triple lens) and extends unchanged to $n = 4$, provided that degenerate configurations are resolved first, because at a tangency the midpoint test cannot distinguish a boundary arc from a point of contact. Two rules suffice. If any pair of discs is disjoint or externally tangent ($d \ge r_{i}+r_{j}$), the common region is empty and its area is zero. A disc that contains another disc (containment, internal tangency, or an identical disc) is redundant for the intersection and is removed before the arcs are summed, so that a boundary shared by coincident discs is integrated once. After these two steps every remaining pair of circles crosses properly. The implementation in the code archive (\texttt{analytic.py}, functions \texttt{lens\_area} and \texttt{intersection\_area}) applies both rules, and its unit tests cover disjoint, externally tangent, internally tangent, contained, coincident and nearly tangent configurations. None of these degenerate cases arises among the observed pair distances, which are generic, but the tolerance matters when the function is used on other data (for example for $c_{ij} = \min(c_{i},c_{j})$, which gives internal tangency).

\emph{Numerical agreement.} We compared the analytic area with grid integration for all 142 valid triples at 2005, 2015 and 2025 (smallest area 0.38 citations, median 10.3) and for the 280 placements (70 quads at 2025, four choices of the last-placed circle each). Against the analytic value, the $500\times 500$ grid used in the pipeline has a maximum absolute error of 0.065 citations for triples (0.072 for quads) and a maximum relative error of 1.5\,\% (2.8\,\% for quads), taken over areas above one citation; the $2000\times 2000$ reference grid has maximum absolute errors of 0.007 and 0.015 citations and maximum relative errors of 0.10\,\% and 0.40\,\%. Because small areas make relative error uninformative, the absolute error is the more relevant measure: it is far below the root-mean-square error of 4.2 citations of the triple reconstruction (Section~\ref{sec:4.4}).

\subsection{Over-determination of four circles}\label{sec:B.4}

Four points in the plane have $8$ coordinates; removing the three rigid motions (two translations and a rotation) leaves five degrees of freedom, while four circles have six pairwise distances. With $D^{(2)}$ the matrix of squared distances, $J = I - \tfrac1n \mathbf{1}\mathbf{1}^{T}$ and $G = -\tfrac12 J D^{(2)} J$, a set of $n$ distances is realizable exactly in the plane if and only if $G \succeq 0$ and $\mathrm{rank}(G) \le 2$ \citep{young1938}. For four points the rank condition is a single constraint on the six distances. Distances derived from observed counts satisfy it only approximately (Section~\ref{sec:4.5}): the diagnostic reported there is the share of squared eigenvalues carried by the third and fourth eigenvalues (the rank condition) together with the occurrence of a negative eigenvalue (positive semidefiniteness). The placement used for the quad area fixes three circles from their three mutual distances and places the fourth from its three distances to them by least squares, so the result depends on which circle is placed last; the residual of that least-squares step is the quantity reported as the placement residual. Triples have no such issue, because three distances always determine a planar triangle once the triangle inequality holds.

\end{document}


\maketitle
\begin{quote}\small\itshape The following material accompanies the paper ``The Planetary Nebulae Morphology Literature: Temporal Co-citation Geometry and Higher-Order Structure.'' Section numbers 1--6 refer to the main paper. This material is not included in the main word count.\end{quote}

\section{Growth-based scaling of the circle model}\label{sec:S1}

The main paper shows that most of the decline of raw pairwise cohesion is geometric scale growth. This section gives the scaling argument behind that observation and the corrected predictions for the triple and quad measures, and identifies what remains to be tested. It is a short argument, not a theory of citation dynamics.

\subsection{Growth of counts and circle radii}\label{sec:S1.1}

Suppose the cumulative citation count of paper $i$ grows over the window as a power law,
\begin{equation}
  c_i(t) \approx A_i\,(t-t_{0})^{\alpha_i},
  \label{eq:growth}
\end{equation}
\noindent where $t_{0}$ is a common origin (we use 1995, one year before the first epoch) and $\alpha_{i}$ is a growth exponent. Linear preferential attachment is one mechanism that gives power-law growth, but we do not assume any mechanism: citation aging, sub-linear attachment, field growth and changes in the citing corpus all affect $\alpha$, and the fit to Equation~\ref{eq:growth} is descriptive. For the six papers of the core pair set, fits to the cumulative counts since 1996 give exponents between 0.45 and 1.11 with mean $\bar{\alpha} = 0.73$. The radius $r_{i} = \sqrt{c_{i}/\pi}$ grows as $t^{\alpha_{i}/2}$.

\subsection{Pairwise cohesion}\label{sec:S1.2}

Write $R_{p} = r_{i}+r_{j}$ and $u_{p} = d_{ij}/R_{p}$ for a core pair $p$, and $\bar R = \langle R_{p}\rangle$. Then $\Gamma_{2} = 1/\langle R_{p}u_{p}\rangle = 1/(\bar R\,u^{w})$ exactly, with the radius-weighted separation $u^{w} = \langle R_{p}u_{p}\rangle/\bar R$ (the unweighted $\tilde\Gamma_{2} = 1/\langle u_{p}\rangle$ differs from $1/u^{w}$ by the covariance of $R_{p}$ and $u_{p}$). If every $u_{p}$ is constant and the radii grow with a common exponent $\alpha/2$, then $\Gamma_{2} \propto t^{-\alpha/2}$ and $\beta = \alpha/2$ ($=1/2$ only for $\alpha = 1$). With heterogeneous exponents this is no longer a theorem: for $r_{i} = B_{i}x^{\alpha_{i}/2}$ with $x = t-t_{0}$ and fixed $u_{p}$, the reference distance $\langle u_{p}(r_{i}+r_{j})\rangle$ has an instantaneous exponent equal to a radius- and pair-weighted mean of the $\alpha_{i}/2$, and the unweighted mean $\bar\alpha/2$ is an approximation to it. We therefore test the argument directly, with the scale-only reference computed on the same core, window (2000--2025), origin and loss as the raw series. The reference, which holds every $u_{p}$ at its 2000 value, has exponent 0.371 at the origin 1995 and 0.305 with a free origin, compared with 0.403 and 0.309 for the raw $\Gamma_{2}$. Over fit windows starting in 2000, 2002, 2005, 2008 and 2011 on the same 14 pairs (origin 1995), the exponents are given in Table~\ref{tab:S1}; the reference and raw exponents converge for later windows, and the normalized exponents stay within 0.03 of zero.

\begin{table}[htbp]
\centering\small
\caption{Power-law exponents of the raw cohesion, the scale-only reference and the normalized cohesion for fit windows ending in 2025 (same 14 pairs; origin 1995).}\label{tab:S1}
\begin{tabular}{rrrr}
\toprule
Fit start year & Observed (raw) & Scale-only reference & Normalized \\
\midrule
2000 & 0.403 & 0.371 & 0.030 \\
2002 & 0.380 & 0.354 & 0.024 \\
2005 & 0.347 & 0.345 & 0.005 \\
2008 & 0.337 & 0.340 & 0.002 \\
2011 & 0.331 & 0.319 & 0.015 \\
\bottomrule
\end{tabular}
\end{table}

For the heterogeneous case, with $x = t-t_{0}$, $r_{i} = B_{i}x^{\alpha_{i}/2}$ and the normalized separations fixed at their baseline values $u_{ij}(s)$, the reference distance is $\sum_{(i,j)\in\mathcal{K}} u_{ij}(s)(r_{i}+r_{j})$ up to a constant, and its instantaneous exponent is
\begin{equation}
  \beta_{ref}(x) = \frac{\sum_{(i,j)\in\mathcal{K}} u_{ij}(s)\,(\alpha_{i}r_{i}+\alpha_{j}r_{j})}{2\sum_{(i,j)\in\mathcal{K}} u_{ij}(s)\,(r_{i}+r_{j})}.
\end{equation}
It varies with time because the relative weights of papers with different growth exponents change. The mean radius sum grows as $t^{0.35}$, near $\bar\alpha/2 = 0.37$. The fitted exponents depend on the origin and window ($0.31$ with a free origin, $t_{0} = 1997.4$; $0.40$ at the origin 1995), and a free-origin estimate is not interchangeable with a growth exponent fitted at a fixed origin. The statement that $\beta$ tracks $\alpha/2$ is a hypothesis supported by one cluster; it does not say why $\alpha < 1$.

Over a finite window a power law is approximated by an exponential with a window-dependent timescale: $\tau_{2}$ rises from 5.9 yr (start 1999) to 10--15 yr (starts 2005--2011; start-year table in Section 2.9 of the main text). It has no single value to compare with a theoretical timescale and we do not do so.

\subsection{Triple and quad overlaps}\label{sec:S1.3}

Areas scale with counts. At fixed relative geometry, the triple overlap $T_{ijk}$ and quad overlap $Q_{ijkl}$ are areas that scale with the circle areas, hence with $r^{2} \propto c \propto t^{\alpha}$. Therefore $\Omega_{3} = 1/\langle T_{ijk}\rangle$ and $\Gamma_{4} = 1/\langle Q_{ijkl}\rangle$ should decline as $t^{-\alpha}$, that is with an exponent of about $2\beta$, twice that of $\Gamma_{2}$ (since $\Gamma_{2}$ scales as $1/r$ and areas as $r^{2}$). The scale-free versions $\tilde\Omega_{3} = 1/\langle T_{ijk}/\pi r_{\min}^{2}\rangle$ and $\tilde\Gamma_{4}$ should be constant.

The exact statements assume a common dilation of all radii and separations. They do not describe these data, in which exponents differ between papers and the support changes, so the nonconstant $\tilde\Omega_{3}$ is not a violation of an exact law but a sign that the premises do not hold. On the 30 triples valid in 2004 (fixed support, 2004--2025), raw $\Omega_{3}$ declines with exponent 0.96 at the origin 1995 ($R^{2} = 0.958$). The mean area $\pi r_{\min}^{2}$ of the smallest circle of these triples grows with exponent 0.76, and a reference that freezes each triple's 2004 normalized overlap $T/(\pi r_{\min}^{2})$ has exponent 0.90 (it departs from the raw series by up to 27\%). The pairwise fit on the same 2004--2025 window gives $\beta = 0.35$, hence $2\beta = 0.71$. The raw triple exponent is thus qualitatively compatible with area scaling but is not a clean quantitative test; the free-origin fit is unstable (exponent 1.7). The scale-free $\tilde\Omega_{3}$ rises by about 35\% until 2007, returns to roughly its 2004 level, and then falls by about 9\% from 2011 to 2025. Because $\tilde\Omega_{3}$ and $\tilde\Gamma_{4}$ are inverse mean areas, a fall means that the mean normalized overlap area \emph{increases}: by 9.9\% for $\tilde\Omega_{3}$, and by 35\% (a 26\% fall of $\tilde\Gamma_{4}$) for the anchor-averaged quad area (Section~4.5). Both changes are subject to support and placement effects. The exponential timescales $\tau_{3}$ and $\tau_{2}$ do not compare these two behaviors: $\tau_{3} > \tau_{2}$ may reflect the fitting of an exponential with a floor to series with different supports and different power-law exponents, and is not evidence that triple overlap ``decays more slowly''; no mechanism is identified.

\subsection{What would test the argument}\label{sec:S1.4}

A quantitative test needs (i) per-paper growth exponents and a model of why $\alpha < 1$ (citation aging versus sub-linear attachment); (ii) a noncircular prediction of the pairwise exponent. Feeding the observed co-citation counts into the lens-area equation would only reproduce the observed distances, so the prediction must instead hold the normalized separations at their baseline values, as in the scale-only reference above, or prescribe co-citation growth independently of the observed counts; and (iii) the same measurements on other specialties or later epochs, with equal-length windows. If $\beta$ tracks the appropriate growth-based reference exponent across specialties, this would support the interpretation that raw cohesion decay is predominantly governed by geometric scale growth; deviations from the reference, together with normalized cohesion measures, would help identify changes in relative co-citation structure. We leave these tests to future work.